# From Zero-Shot to Fine-Tuned: Speech-in-Noise Intelligibility Benefits Across Open-Source Voice-Cloning Systems

**Yang Chao[1], Han Wang[2,3,4,5], Patti Adank[1], Josef Schlittenlacher[1]**

1) Department of Human Communication Sciences, University College London, London, WC1N 1PF, United Kingdom
2) School of Psychology, University of Roehampton, London, SW15 4JD, United Kingdom
3) Centre for Research in Psychological Wellbeing, University of Roehampton, London, SW15 4JD, United Kingdom
4) Clinical Systems Neuroscience Section, Department of Developmental Neurosciences, Great Ormond Street Institute of Child Health, University College London, London, WC1N 1EH, United Kingdom
5) Combined Universities Brain Imaging Centre, Department of Psychology, Royal Holloway University of London, London, TW20 0EX, United Kingdom

Email: yang.chao.25@alumni.ucl.ac.uk

## Abstract

Cloned voices, compared with their human originals, have been shown to be more intelligible to human listeners in noise, but evidence has largely come from a single commercial system. To assess the generalisability of this intelligibility benefit and improve technical transparency, we compared four diverse open-source voice-cloning systems across ten talkers and four noise levels. We systematically compared two cloning strategies, zero-shot and speaker-specific fine-tuning, within each system to examine how adapting model parameters to individual talkers, potentially enabling closer reproduction of talker characteristics, affects speech-in-noise intelligibility.

Automatic speech recognition enabled large-scale intelligibility evaluation, and our results showed high correspondence with human-listener data. Cloned speech was generally more intelligible in noise than matched human originals, with larger gains for less intelligible talkers. Fun-CosyVoice3 showed the largest benefits under both cloning strategies (up to 16.2% and 11.9%, respectively). Compared with zero-shot, fine-tuning significantly improved intelligibility only for XTTS-v2 (up to 8.3%), pretrained on the smallest dataset, potentially through substantial gains in voice-cloning quality (computationally assessed speaker similarity and naturalness). For systems pretrained on substantially larger datasets, fine-tuning maintained or modestly improved already high zero-shot cloning quality, yet yielded little intelligibility change (F5-TTS) or significant reductions (Fish Audio and Fun-CosyVoice3, up to 3.3% and 4.6%, respectively), potentially attenuating cloning-related intelligibility benefits through closer reproduction of talker-specific characteristics. These findings highlight large-scale pretrained systems’ potential for intelligibility-enhancing zero-shot cloning in personalised and assistive communication, whereas speaker-specific fine-tuning may be valuable for reproducing particular talker characteristics required in speech perception research and audiological assessment.

# 1. Introduction

Text-to-speech (TTS) systems convert written text into synthetic speech (Tan et al., 2021; Taylor, 2009). Earlier approaches included concatenating prerecorded speech segments and using hidden Markov models to predict acoustic parameters from text (Zen et al., 2009). Contemporary TTS systems largely rely on deep neural networks (DNNs), which have substantially improved the quality and flexibility of speech synthesis (N. Li et al., 2019; Shen et al., 2018; Tan et al., 2021). One example of this increased flexibility is voice cloning, which has advanced rapidly in recent years (Farid, 2022; McGettigan et al., 2025). Unlike generic TTS systems, which offer only a predefined set of voices, contemporary DNN-based voice-cloning systems can synthesise new speech in the voice of a specified individual from as little as a few seconds of reference speech (Arık et al., 2018; Y. Jia et al., 2018). The resulting voice clones can closely resemble their target talkers and sound sufficiently realistic that human listeners often struggle to distinguish them from human speech (Barrington et al., 2025; Lavan et al., 2025).

The increasing accessibility and perceptual realism of voice cloning have drawn considerable research attention to voice authenticity and potential misuse (Farid, 2022; McGettigan et al., 2025), whereas its potential communicative benefits have received comparatively less empirical attention. In augmentative and alternative communication (AAC), for example, voice cloning can provide a personalised synthetic voice for individuals who have lost, or are at risk of losing, functional speech (Judge & Hayton, 2022; McGettigan et al., 2025). Familiar voices can also be more intelligible than unfamiliar voices under difficult listening conditions, including for older listeners and those with hearing loss (Domingo et al., 2020; Holmes et al., 2018; Souza et al., 2013). If relevant talker-specific characteristics are preserved, familiar cloned voices might retain some of this voice-familiarity benefit. Beyond communicative applications, voice cloning offers new opportunities for more ecologically relevant speech perception research and audiological assessment. Recording large and diverse sets of human speech materials can be resource-intensive (Fatehifar et al., 2025, 2026; Shahidi et al., 2025). Contemporary voice cloning enables natural-sounding speech to be generated on demand and at scale, potentially reflecting a wider range of talker characteristics encountered in everyday communication while maintaining experimental control over linguistic content (Calandruccio et al., 2025; Shahidi et al., 2025).

However, perceptual realism and human–clone speaker similarity alone are insufficient to establish whether cloned speech can serve as a functional substitute for corresponding human speech in these applications. Because everyday communication often takes place in the presence of background noise, cloned voices used in assistive communication should ideally be at least as intelligible as their human originals under such conditions (Creer et al., 2013; Hyppa-Martin et al., 2024). For speech perception research and audiological assessment, where intelligibility is often a key outcome, characterising cloning-related changes in intelligibility can inform stimulus calibration and the interpretation of listener performance (Calandruccio et al., 2025; Shahidi et al., 2025). Accordingly, matched human–clone comparisons are essential for understanding the functional consequences of voice cloning for speech perception and communication.

## 1.1 Human–Clone Intelligibility Across Systems and Talkers

Speech synthesised by pre-DNN TTS systems was generally less intelligible to human listeners than natural speech, particularly under adverse listening conditions (Clark, 1983; Cooke et al., 2013; Nixon et al., 1986; Pisoni et al., 1985). However, recent studies have shown that contemporary DNN-based TTS can generate speech as intelligible as, or even more intelligible than, natural speech to human listeners in noise. Ibelings et al. (2022) tested 21 native German listeners with self-reported normal hearing and found speech-recognition thresholds approximately 1.2 dB lower for two synthetic German voices from the commercial Acapela Cloud Service (Acapela Group, n.d.) than for a natural male voice. Ma and Tang (2024) compared three synthetic Mandarin voices, one from each of three commercial TTS systems—Google Cloud TTS (Aharon, 2018), Amazon Polly (Amazon Web Services, n.d.) and Microsoft Azure (Q. Liao et al., 2021)—with a natural female voice in speech-shaped noise (−9, −4 and +1 dB SNR) and speech-modulated noise (−12, −7 and −2 dB SNR). The Amazon and Google voices showed intelligibility benefits for nine native Mandarin listeners with normal hearing, whereas no significant benefits were observed for eight listeners with hearing loss. However, both studies compared multiple generic TTS voices with a single unmatched human voice. Given natural variation in intelligibility across talkers (Hazan & Markham, 2004; Paulus et al., 2020), it remains unclear how much of the observed benefit was attributable to speech synthesis itself and how much to differences between talkers.

Voice cloning allows this limitation to be addressed through direct comparisons between cloned voices and their matched human originals. Adank and Wang (2026b) used ElevenLabs, a commercial voice-cloning platform, to clone ten native British English talkers using approximately six minutes of reference speech per talker from the Acoustics Research Unit (ARU) corpus (Hopkins et al., 2019). Eighty young adult native speakers of British English (18–35 years) completed a keyword-recognition task using matched human and cloned versions of 80 IEEE sentences (Rothauser et al., 1969) per talker in speech-shaped noise at four signal-to-noise ratios (SNRs: −6, −3, 0 and +3 dB). Averaged across SNRs, cloned speech showed an intelligibility benefit of 13.4%, with benefits across all ten talkers ranging from 4.9% to 22.3%. Two subsequent studies using the same human–clone speech pairs provided further evidence for the generalisability of this benefit. Also using speech-shaped noise, Adank and Wang (2026a) reported an average benefit of 11.8% among 40 middle-aged native speakers of British English (45–65 years), with larger benefits at lower SNRs. Wang et al. (2026) found that the intelligibility benefit persisted following six-band noise vocoding, with 13.2% higher recognition accuracy for cloned speech among 80 young adult native speakers of British English (19–35 years).

However, other matched human–clone comparisons have reported less consistent benefits across talkers. Calandruccio et al. (2025) tested 17 young English-speaking adults with normal hearing using meaningful and nonsense sentences from five female American English talkers and their ElevenLabs clones. In speech-shaped noise at −6 dB SNR, no significant overall intelligibility difference was found, with cloning-related effects ranging from −10.6% to +17.1% across talkers and sentence types. Bottalico et al. (2026), also using ElevenLabs, tested 29 native English listeners with normal hearing using speech from five talkers with dysphonia and six vocally healthy talkers and their clones in multi-talker babble at 0 dB SNR. Cloning substantially improved intelligibility for talkers with dysphonia, particularly male talkers (from 35.5% to 66.5%), whereas benefits for vocally healthy talkers were less consistent.

Although these studies examined cloned-speech intelligibility across diverse listener populations, talker characteristics and listening conditions, all five relied on a single commercial platform, ElevenLabs. Its underlying model architectures, training procedures and version histories are not fully disclosed. Consequently, these studies evaluated potentially different point-in-time implementations of ElevenLabs that may not be traceable or accessible in the future, limiting technical transparency and reproducibility.

In contrast, Shahidi et al. (2025) compared three open-source voice-cloning systems—VALL-E X, XTTS-v2 and E2—using a single male Southern Standard British English talker from the Bamford–Kowal–Bench (BKB) sentence corpus. They recruited 73 native English speakers raised in Britain to assess intelligibility in multi-talker babble across nine SNRs. Only XTTS-v2 showed a significant intelligibility advantage over the human original (approximately 0.6 dB lower speech-recognition threshold), suggesting that cloning-related benefits may vary across systems.

Taken together, previous studies have examined multiple target talkers using a single commercial platform or compared multiple open-source systems using a single target talker. Given the observed variability in cloning-related intelligibility benefits across talkers in studies using ElevenLabs, a systematic comparison of diverse open-source voice-cloning systems across multiple target talkers is needed to assess the generalisability of these benefits while improving technical transparency and reproducibility.

## 1.2 Speaker-Specific Fine-Tuning

Beyond comparing human–clone intelligibility across systems and talkers, a further question is whether speaker-specific fine-tuning can help cloned speech reproduce more of the target speaker’s fine-grained characteristics, potentially affecting its intelligibility in noise. Two contrasting approaches to voice cloning are reference-conditioned zero-shot synthesis and speaker-specific fine-tuning (Arık et al., 2018; Huang et al., 2022). In zero-shot cloning, a model pretrained on large multi-speaker datasets uses a short target-speaker recording as reference during synthesis without updating its parameters for that speaker (Casanova et al., 2022; Y. Jia et al., 2018; Patel et al., 2025). Speaker-specific fine-tuning, by contrast, uses additional target-speaker recordings to continue training the pretrained model and update some, or all, of its parameters before synthesis, yielding a speaker-adapted model that may reproduce target-speaker characteristics more closely during synthesis (Arık et al., 2018; Hong et al., 2024). Comparing zero-shot and fine-tuned synthesis within the same pretrained model therefore provides a controlled way to vary speaker-specific parameter updating as a potential means of altering speaker-profile preservation and, in turn, to examine corresponding changes in cloned-speech intelligibility.

However, previous studies of cloned-speech intelligibility have relied exclusively on zero-shot synthesis, whether using the commercial ElevenLabs platform (Adank & Wang, 2026a, 2026b; Bottalico et al., 2026; Calandruccio et al., 2025; Wang et al., 2026) or open-source voice-cloning systems (Shahidi et al., 2025). Research on speaker-specific TTS adaptation has shown that fine-tuning can strengthen target-speaker similarity while maintaining speech naturalness and clean-speech intelligibility, the latter commonly estimated using word or character error rates (WER/CER) from automatic speech recognition (ASR)—metrics primarily used to detect synthesis errors in rendering the intended linguistic content, rather than to assess the robustness of speech intelligibility to masking noise (Arık et al., 2018; Basher et al., 2025; Casanova et al., 2022; Huang et al., 2022; Neekhara et al., 2021; Székely et al., 2025). The effects of speaker-specific fine-tuning on speech-in-noise intelligibility therefore remain unclear.

## 1.3 The Present Study

The present study aimed to assess the generalisability of cloning-related intelligibility benefits across diverse open-source voice-cloning systems and target talkers while improving technical transparency and reproducibility. It further aimed to investigate how two contrasting cloning strategies, zero-shot synthesis and speaker-specific fine-tuning, differ in their effects on speech-in-noise intelligibility.

We compared four contemporary open-source voice-cloning systems: XTTS-v2 (Casanova et al., 2024), F5-TTS (Y. Chen et al., 2025), Fun-CosyVoice3 (Du et al., 2025), and Fish Audio S2 Pro (S. Liao et al., 2026). Following Adank and Wang (2026b), we used the same ten native British English talkers and 80 IEEE test sentences per talker (Rothauser et al., 1969) from the ARU speech corpus (Hopkins et al., 2019). For each of the four open-source systems, we generated zero-shot clones and fine-tuned the pretrained model separately for each target talker to generate fine-tuned clones. We also included the ElevenLabs clones from their study as a commercial reference. The eight open-source conditions, together with the human originals and ElevenLabs reference, were evaluated using the same speech-shaped noise masker at four SNRs (−6, −3, 0 and +3 dB), yielding 32,000 speech-in-noise stimuli.

The scale of this comparison motivated a computational evaluation approach, enabling efficient and reproducible assessment across systems, talkers and cloning strategies (Cooper et al., 2024; Fontan et al., 2020). Speech-in-noise intelligibility, the primary outcome, was assessed using Whisper (Radford et al., 2023), an automatic speech recognition (ASR) model, with validation against human-listener data from Adank and Wang (2026b) for the shared human-original and ElevenLabs conditions. Human–clone speaker similarity and naturalness were assessed using a WavLM-based speaker-verification model (S. Chen et al., 2022) and NISQA-TTS (Mittag & Möller, 2020), respectively, as two complementary measures of voice-cloning quality to provide a broader context for interpreting intelligibility differences across systems and cloning strategies.

We addressed the following research questions:

**RQ1:** How does speech-in-noise intelligibility differ between cloned voices and their matched human originals across open-source voice-cloning systems and target talkers?

**RQ2:** How does speaker-specific fine-tuning affect cloned speech-in-noise intelligibility relative to zero-shot synthesis across open-source voice-cloning systems and target talkers?

# 2. Methods

## 2.1 Materials

### 2.1.1 Speech Corpus and Data Partitioning

Speech materials were drawn from the publicly available Acoustics Research Unit (ARU) corpus (Hopkins et al., 2019), in which 12 adult native British-English speakers each produced all 720 IEEE sentences (Rothauser et al., 1969). Following Adank and Wang (2026b), the present study included the ten native speakers from England (six female, four male; aged 21–47 years), whose accents had been screened as not strongly regional and who had no reported hearing or speech impairment. Full corpus recording details are reported in Hopkins et al. (2019).

For each talker, the 720 utterances were divided into four non-overlapping pools. The same 80 sentences used in Adank and Wang’s (2026b) behavioural experiment formed the held-out test set; 40 were reserved for reference conditioning, and the remaining 600 were divided into 540 training and 60 validation utterances for speaker-specific fine-tuning. After model-specific zero-shot reference requirements were established, unused reference utterances were added to the corresponding training pool, while the validation and test sets remained unchanged. Final model-specific reference and training sizes are reported in Section 2.1.2. Before cloning, all ARU recordings were converted to 22.05-kHz mono, 16-bit PCM WAV files and normalised to a common root-mean-square (RMS) target level of −24 dBFS.

### 2.1.2 Cloned-Speech Generation

Contemporary voice-cloning systems typically use a target speaker’s reference speech to condition synthesis on that speaker’s characteristics, generating one or more intermediate speech representations that are ultimately converted into a waveform by a decoder (Du et al., 2025; S. Liao et al., 2026). The four open-source systems examined here differ in how they generate these intermediate representations, using autoregressive generation, flow matching, or a hybrid of the two. In speech generation, autoregressive (AR) models predict an audio sequence one element at a time, conditioning each prediction on preceding elements (van den Oord et al., 2016). Flow-matching-based generation, by contrast, learns to progressively transform random noise into target acoustic representations (Lipman et al., 2023).

**XTTS-v2** (Casanova et al., 2024) used the coqui/XTTS-v2 pretrained checkpoint (released in December 2023). It combines a GPT-2-based autoregressive speech-token generator (Radford et al., 2019) with a HiFi-GAN-based waveform decoder (Kong et al., 2020). Its principal reported components total approximately 480 million parameters. The model was pretrained on approximately 27,000 hours of speech across 16 languages, including around 15,000 hours of English from LibriTTS-R (Koizumi et al., 2023), Libri-Light (Kahn et al., 2020), and predominantly internal audiobook-like data.

**F5-TTS** (Y. Chen et al., 2025) used the F5TTS_v1_Base/model_1250000.safetensors checkpoint (released in March 2025). It uses a fully non-autoregressive flow-matching architecture with a Diffusion Transformer backbone (Peebles & Xie, 2023) and a pretrained Vocos waveform decoder (Siuzdak, 2024). The model contains approximately 340 million parameters and was pretrained on approximately 95,000 h of filtered English and Chinese speech from the Emilia corpus (He et al., 2024).

**Fun-CosyVoice3** (Du et al., 2025) used the FunAudioLLM/Fun-CosyVoice3-0.5B-2512 checkpoint (released in December 2025). Its hybrid architecture combines Qwen2-based autoregressive speech-token generation (A. Yang et al., 2024) with a Diffusion-Transformer flow-matching acoustic stage (Peebles & Xie, 2023) and a causal HiFTNet-based waveform decoder (Y. A. Li et al., 2023). Its principal generative components total approximately 800 million parameters, and the model was pretrained on approximately 1 million h of speech across nine languages, with expanded coverage of Chinese accents, dialects, and expressive speaking styles.

**Fish Audio S2 Pro** (S. Liao et al., 2026) used the fishaudio/s2-pro checkpoint (released in March 2026). Its dual-autoregressive architecture (S. Liao, Wang, et al., 2024) combines a Slow AR stage for semantic-token prediction with a Fast AR stage for predicting finer residual acoustic tokens, followed by an EVA-GAN waveform decoder (S. Liao, Lan, & Zachariah, 2024). The model contains approximately 5 billion parameters and was pretrained on more than 10 million h of audio spanning approximately 80 languages and dialects.

## Zero-Shot Synthesis

For zero-shot synthesis, each pretrained checkpoint generated the 80 held-out test sentences from target-speaker reference speech without speaker-specific parameter updating. Because the systems differed in supported reference format and recommended duration, reference conditioning was configured separately for each model rather than imposing a common duration. For each system, candidate reference configurations around the officially recommended settings were evaluated using the first 10 sentences from Speaker 01’s training set. The first author auditioned the synthesised outputs, assessing pronunciation accuracy, prosodic naturalness, and the presence of unusually long pauses. The configuration judged to yield the best overall perceptual quality was applied uniformly to all ten talkers within each system. Across the four systems, the selected configurations ultimately used two to ten utterances from the beginning of the same ordered 40-utterance reference pool. Final configurations and key inference settings are summarised in Supplementary Table S1.

The 40-utterance pool had initially been reserved to accommodate differing model-specific reference requirements. After the reference configurations were fixed, unused reference utterances were added to the original 540-utterance training set to maximise speaker-specific data for fine-tuning. This yielded 570, 578, 573, and 576 training utterances per talker for XTTS-v2, F5-TTS, Fun-CosyVoice3, and Fish Audio S2 Pro, respectively; the 60 validation and 80 test utterances remained unchanged.

## Speaker-Specific Fine-Tuning

Speaker-specific fine-tuning was performed independently for each of the ten talkers and four systems, yielding 40 fine-tuned models in total. Model-specific strategies and hyperparameter tuning were used because the systems differed in architecture and supported procedures. Across the four systems, fine-tuning targeted speaker-conditioned generative components upstream of waveform decoding, while other parameters remained fixed.

*XTTS-v2.* Fine-tuning followed the official Coqui implementation, with full-parameter updating of the autoregressive GPT component (Casanova et al., 2024; Coqui AI, n.d.).

*F5-TTS.* The conditional flow-matching model was fully fine-tuned following the official implementation (Y. Chen et al., 2025; SWivid, n.d.).

*Fun-CosyVoice3.* Initial Speaker 01 runs using the official autoregressive fine-tuning pathway showed less stable validation behaviour and were not retained (Du et al., 2025; FunAudioLLM, n.d.). The final strategy was adapted from a documented community Fun-CosyVoice3 LoRA implementation targeting the autoregressive component (Instavar, 2026). LoRA approximates fine-tuning updates with low-rank matrices, thus keeping the number of fine-tuned parameters much smaller than the frozen pretrained model weights (Hu et al., 2022).

*Fish Audio S2 Pro.* Initial Speaker 01 runs using the official Slow-AR LoRA pathway showed less stable validation behaviour and were not retained (Fish Audio, n.d.). The final strategy used Fast-AR-only LoRA following a documented community implementation for S2 Pro single-speaker fine-tuning (Enucatl, 2026).

Given the substantial computational cost of conducting separate hyperparameter searches for all ten talkers across the four systems, hyperparameter tuning was conducted on the first talker (Speaker 01) for each system, with each system’s final configuration selected based on validation loss trajectories to assess convergence and optimisation stability. The selected hyperparameters were applied unchanged to the remaining nine talkers. For each talker, the checkpoint with the lowest validation loss was retained for cloned-speech synthesis. Supplementary Table S2 summarises the final configurations; full Speaker 01 search spaces are provided in Supplementary Table S3.

Figure 1 shows the training and validation loss trajectories for Speaker 01 across the four models; corresponding trajectories for all ten talkers are provided in Supplementary Figures S1–S4. Within each system, broadly similar optimisation patterns were observed across all ten talkers under the selected hyperparameter configuration. For XTTS-v2, F5-TTS, and Fun-CosyVoice3, validation loss generally declined over the 80 epochs, with progressively smaller improvements towards the end of training, suggesting that further training might yield only modest gains. Fun-CosyVoice3 retained a train–validation loss gap across talkers, indicating a closer fit to the training utterances than to the validation utterances from the same speaker. Despite this gap, validation loss declined overall across the 80 epochs, and the adopted LoRA configuration produced the most stable validation trajectories among those tested on Speaker 01. For Fish Audio S2 Pro, validation loss typically reached its minimum after four to five epochs.

**Figure 1**

*Training and Validation Loss for Selected Fine-Tuning Configurations (Speaker 01)*

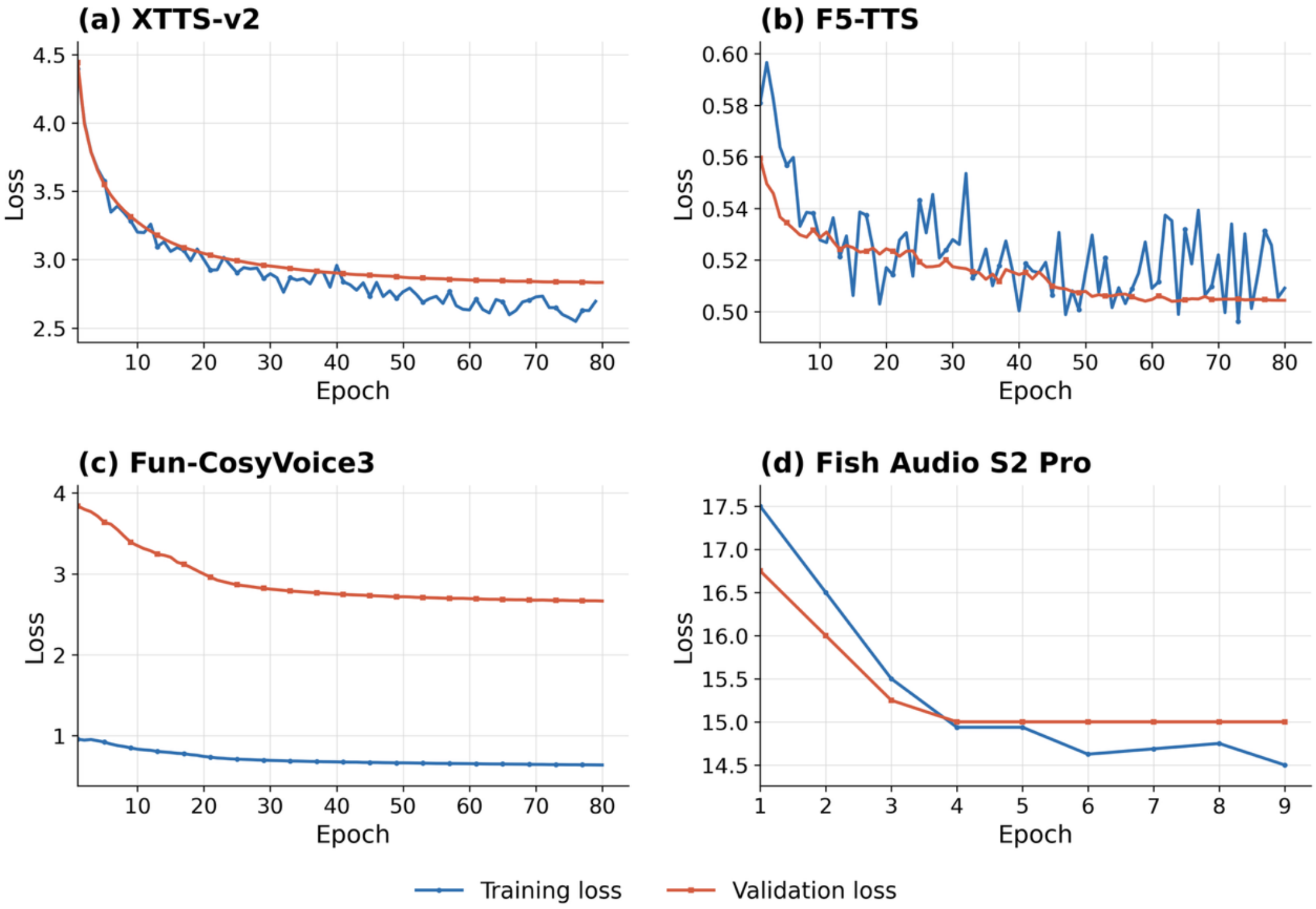

*Note.* Loss values are model-specific and are not directly comparable across systems.

In total, 40 speaker-specific fine-tuned models (10 talkers × 4 open-source systems) were obtained. Each fine-tuned model generated clones of the test utterances using the same target-speaker reference recordings and configurations as in zero-shot synthesis, thereby holding inference-time conditioning inputs and settings constant between the two cloning strategies within each system. The code and implementation details for zero-shot synthesis and speaker-specific fine-tuning are available in the accompanying GitHub repository (see Data Availability).

### 2.1.3 Speech-in-Noise Stimulus Preparation

To assess speech-in-noise intelligibility, we used the same 6-s speech-shaped noise recording as Adank and Wang (2026b), following Adank et al. (2009). Before mixing speech and noise, all clean test utterances were converted to 22.05-kHz mono WAV files and normalised to a common RMS target level of approximately −29 dBFS. Each clean test utterance was mixed with this noise at SNRs of −6, −3, 0, and +3 dB. For each utterance, a duration-matched noise segment was extracted from a random position within the recording and reused across the four SNRs, with the noise RMS adjusted separately for each SNR. After mixing, all stimuli were normalised to a common RMS level of −29 dBFS and saved as 22.05-kHz mono, 16-bit PCM WAV files. The final stimulus set comprised ten speech conditions (human originals, eight open-source cloning conditions, and ElevenLabs clones generated by Adank and Wang (2026b) in December 2024), each containing the same 80 test sentences from each of the ten talkers, yielding 8,000 clean utterances and 32,000 speech-in-noise stimuli.

## 2.2 Experimental Design

Figure 2 provides an overview of the study, from speech material preparation to computational evaluation. Speech-in-noise intelligibility was evaluated using noisy stimuli across the four SNRs, whereas human–clone speaker similarity and naturalness were assessed using the corresponding clean recordings.

**Figure 2**
*Study Overview*

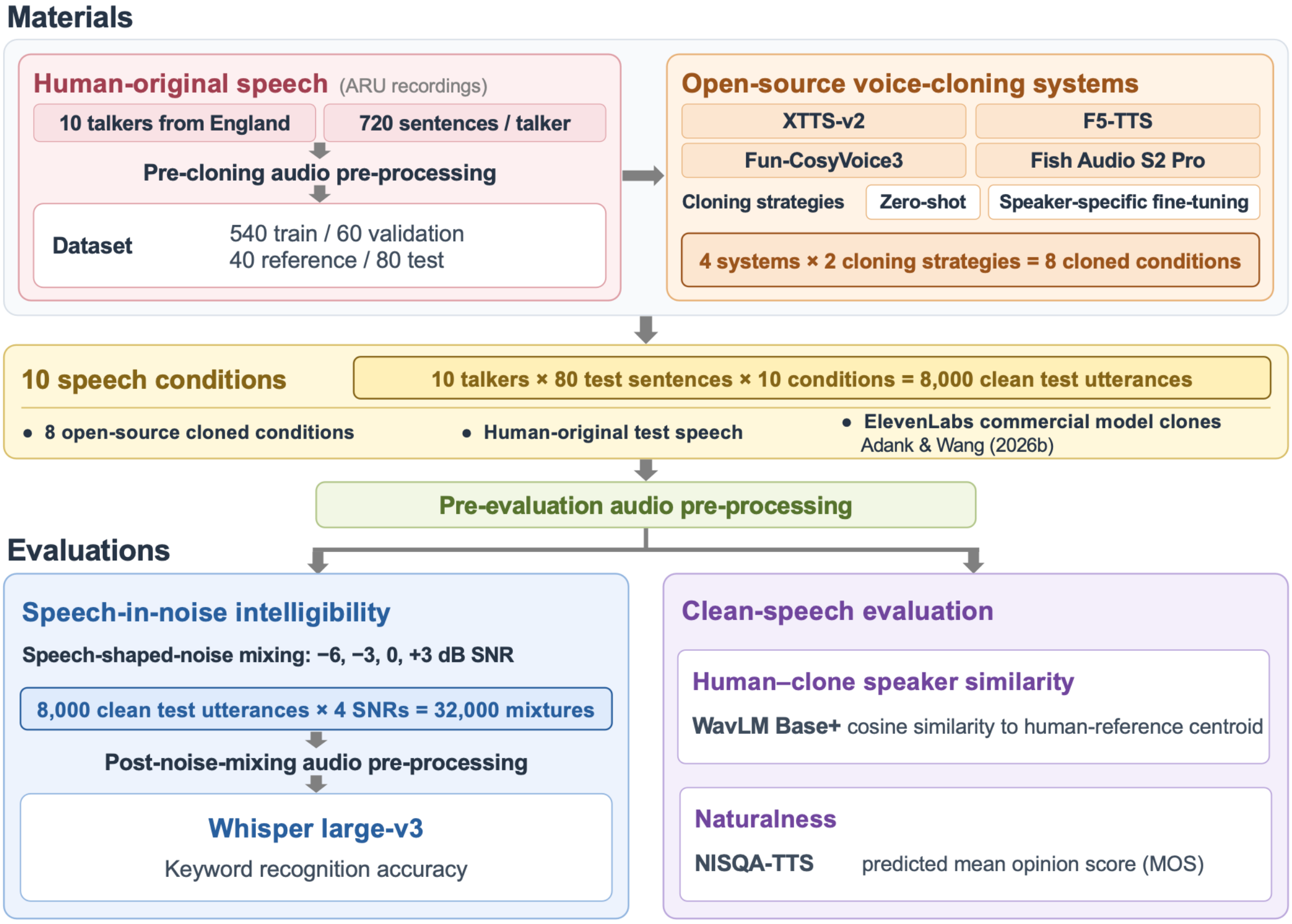

### 2.2.1 Speech-in-Noise Intelligibility

Automatic speech recognition (ASR) models have increasingly been used for objective intelligibility assessment, as they convert spoken language into text, closely paralleling the transcription task commonly used in human-listener intelligibility studies (Karbasi & Kolossa, 2022; Kim et al., 2024). Whisper (Radford et al., 2023), a contemporary DNN-based ASR model, was selected because it has demonstrated substantial correspondence with human-listener speech recognition performance across talkers and adverse listening conditions (Kim et al., 2024; Patman & Chodroff, 2024; Y. Yang et al., 2025). All speech-in-noise stimuli were transcribed using Whisper large-v3 (openai-whisper version 20250625), with English as the target language. The no_speech_threshold was disabled to prevent difficult low-SNR stimuli from returning empty transcriptions.

Whisper transcriptions were scored against the five predefined keywords for each of the 80 IEEE test sentences (Rothauser et al., 1969) using a custom Python script. Keyword recognition accuracy was calculated as the proportion of the five target keywords correctly recognised per utterance. Keywords and transcriptions were lowercased and normalised for punctuation and whitespace. Following Adank and Wang (2026b), exact matches and regular -s, -ed, and -ing variants were accepted, whereas lexical substitutions, synonyms, homophones, and partial compound-word matches were scored as incorrect. Manual review of a stratified sample of 800 transcriptions (4,000 keyword slots) identified five cases in which adjacent target keywords were merged into a single token (e.g., light weight → lightweight); the scoring rules were therefore extended to accept such mergers when both keywords were fully preserved. For the other 3,995 keyword slots, the automatic and manual evaluations agreed.

### 2.2.2 Human–Clone Speaker Similarity

Human–clone speaker similarity was measured using speaker embeddings from the WavLM Base+ speaker-verification model (microsoft/wavlm-base-plus-sv; S. Chen et al., 2022), a pretrained deep-neural speech-representation model. Each utterance was represented as a fixed-length speaker embedding. Cosine similarity between speaker embeddings is widely used in voice-cloning evaluation to quantify resemblance between cloned speech and its human source, with higher values indicating greater similarity (Y. Chen et al., 2025; Christop et al., 2026). For each talker, embeddings from the 80 clean human test utterances were averaged to form a reference centroid, providing a more stable representation of the target speaker that reduces dependence on utterance-specific phonetic content (Huang et al., 2022).

Cosine similarity between each cloned-utterance embedding and the corresponding human centroid was calculated and averaged across the 80 utterances to obtain one talker-level similarity score per cloned condition. To capture natural within-speaker variation in human-original speech, 120 additional human-original utterances from each talker’s training pool were compared with the centroid derived from that talker’s 80 human test utterances. This provided an empirical benchmark for the similarity expected between independent utterances from the same human speaker, allowing cloned-speech similarity to be interpreted relative to natural within-speaker variability rather than using a cosine similarity of 1 as an idealised benchmark for speaker reproduction (S. Chen et al., 2025).

### 2.2.3 Naturalness

Naturalness was assessed using NISQA-TTS v1.0 (nisqa_tts.tar; Mittag & Möller, 2020), a reference-free deep neural network trained on human naturalness ratings to predict speech naturalness on a five-point mean opinion score (MOS) scale. The model has been widely used in computational evaluation of synthesised speech (Ao et al., 2022; Z. Jia et al., 2024; C. Le et al., 2024). NISQA-TTS scores were averaged across the 80 clean test utterances to obtain one talker-level value per speech condition. The 800 human-original utterances (10 talkers × 80 sentences) were also scored as a natural-speech reference.

## 2.3 Statistical Analysis

For inferential analyses of speech-in-noise intelligibility, two separate binomial generalised linear mixed-effects models (GLMMs) with a logit link were fitted to Whisper keyword recognition accuracy in R using lme4 (Bates et al., 2015), one for each research question. For each utterance, correctly and incorrectly recognised keywords were entered as a binomial response out of five. In both models, SNR was treated as a categorical variable, and random intercepts were included for talker and sentence. Both models were checked for convergence, singularity, and overdispersion. Omnibus fixed effects were evaluated using Type II Wald $\chi^2$ tests in car (Fox & Weisberg, 2019), with estimated marginal means and Holm-corrected (Holm, 1979) follow-up contrasts obtained using emmeans (Lenth, 2025). All reported differences in keyword recognition accuracy are expressed as absolute differences on the percentage scale.

To examine human–clone intelligibility differences across systems and talkers (RQ1), the first GLMM included speech condition (ten levels), SNR (four levels), and their interaction as fixed effects, testing whether intelligibility differences between cloned voices and their matched human originals varied across systems and SNRs.

For RQ2, the effects of speaker-specific fine-tuning on speech-in-noise intelligibility relative to zero-shot synthesis were examined at two levels. At the system level (i.e. across the ten talkers), we examined changes in overall intelligibility levels. The second GLMM was restricted to the eight open-source cloned speech conditions (four systems × two cloning strategies). Fixed effects were voice-cloning system (four levels), cloning strategy (two levels), SNR (four levels), and all interactions, testing the effects of fine-tuning on intelligibility and whether these effects varied across systems and SNRs.

At the talker level, we examined how fine-tuning affected the preservation of relative intelligibility patterns across talkers. Keyword recognition accuracy was first averaged across the four SNRs to obtain one value per talker and speech condition. Within each open-source system, zero-shot and fine-tuned intelligibility scores were separately regressed on the corresponding human-original scores across the ten talkers. Pearson’s r quantified the strength of human–clone intelligibility correspondence, while the regression slope indexed the extent to which between-talker intelligibility differences were compressed or expanded relative to human originals. Given the ten-talker sample, changes in Pearson’s r and regression slope following fine-tuning were examined descriptively. The same human–clone correspondence analysis was also conducted for the ElevenLabs clones as a commercial reference.

To assess how well Whisper-based intelligibility estimates reflected human-listener performance, Whisper keyword recognition accuracy was compared with human-listener keyword recognition accuracy reported by Adank and Wang (2026b) for the shared human-original and ElevenLabs conditions. Both measures were averaged across the four SNRs to obtain one value per talker and condition. Pearson’s $r$ was calculated across the ten talkers for each condition, with $R^2$ reported as the proportion of variance in human-listener keyword recognition accuracy accounted for by Whisper keyword recognition accuracy.

For human–clone speaker similarity and naturalness, zero-shot and fine-tuned talker-level scores were compared within each open-source system using paired-samples t-tests, with Holm correction applied across the four systems separately for each outcome. Human-original reference scores and the ElevenLabs commercial reference were included for descriptive comparison.

# 3. Results

## 3.1 Behavioural Validation of ASR-Based Intelligibility

Whisper keyword recognition accuracy showed strong positive correlations with human-listener keyword recognition accuracy across talkers in the two conditions shared with Adank and Wang’s (2026b) behavioural study: human-original speech and ElevenLabs. Whisper keyword recognition accuracy accounted for 81.4% of the variance in human-listener keyword recognition accuracy for human-original speech ($r = 0.902$) and 94.2% for ElevenLabs ($r = 0.970$). The talker-level human-listener and Whisper keyword recognition accuracy scores used in the correlation analyses are provided in Supplementary Table S4.

## 3.2 Human–Clone Speech-in-Noise Intelligibility

For RQ1, Figure 3 compares the speech-in-noise intelligibility of cloned voices with that of their matched human originals across systems and SNRs, averaged across the ten target talkers. Keyword recognition accuracy increased monotonically with SNR across all speech conditions. The separation between human and cloned speech was greatest at −6 dB, where cloned conditions ranged from clear advantages over human-original speech to disadvantages. From −3 dB to +3 dB, all nine cloned conditions were numerically more intelligible than human-original speech, with between-condition differences narrowing as SNR increased and performance approached ceiling at +3 dB.

The first GLMM, which included all ten speech conditions, showed significant effects of speech condition, $\chi^2(9) = 984.43$, $p < .001$, and SNR, $\chi^2(3) = 33,460.97$, $p < .001$, as well as a significant speech condition × SNR interaction, $\chi^2(27) = 362.56$, $p < .001$ (Supplementary Table S5). Given this interaction, follow-up contrasts compared each cloned condition with human-original speech within each SNR.

At −6 dB, five cloned conditions significantly exceeded human-original speech (+3.6% to +16.2%, all $p_Holm \leq .01$), led by Fun-CosyVoice3 zero-shot (+16.2%), whereas ElevenLabs and both Fish Audio conditions were significantly less intelligible (−5.6% to −3.3%, all $p_Holm \leq .01$). XTTS-v2 zero-shot did not differ significantly (+0.6%, $p_Holm = .579$). At −3 dB, eight cloned conditions showed significant advantages (+4.3% to +16.0%, all $p_Holm \leq .001$), whereas fine-tuned Fish Audio did not differ significantly (+1.2%, $p_Holm = .315$). At 0 and +3 dB, all nine cloned conditions significantly exceeded human-original speech, with advantages narrowing from +3.5% to +6.3% to +1.3% to +2.2%, respectively (all $p_Holm \leq .001$). Full SNR-specific contrasts are reported in Supplementary Table S6.

**Figure 3**
*Whisper Keyword Recognition Accuracy by Speech Condition and SNR*

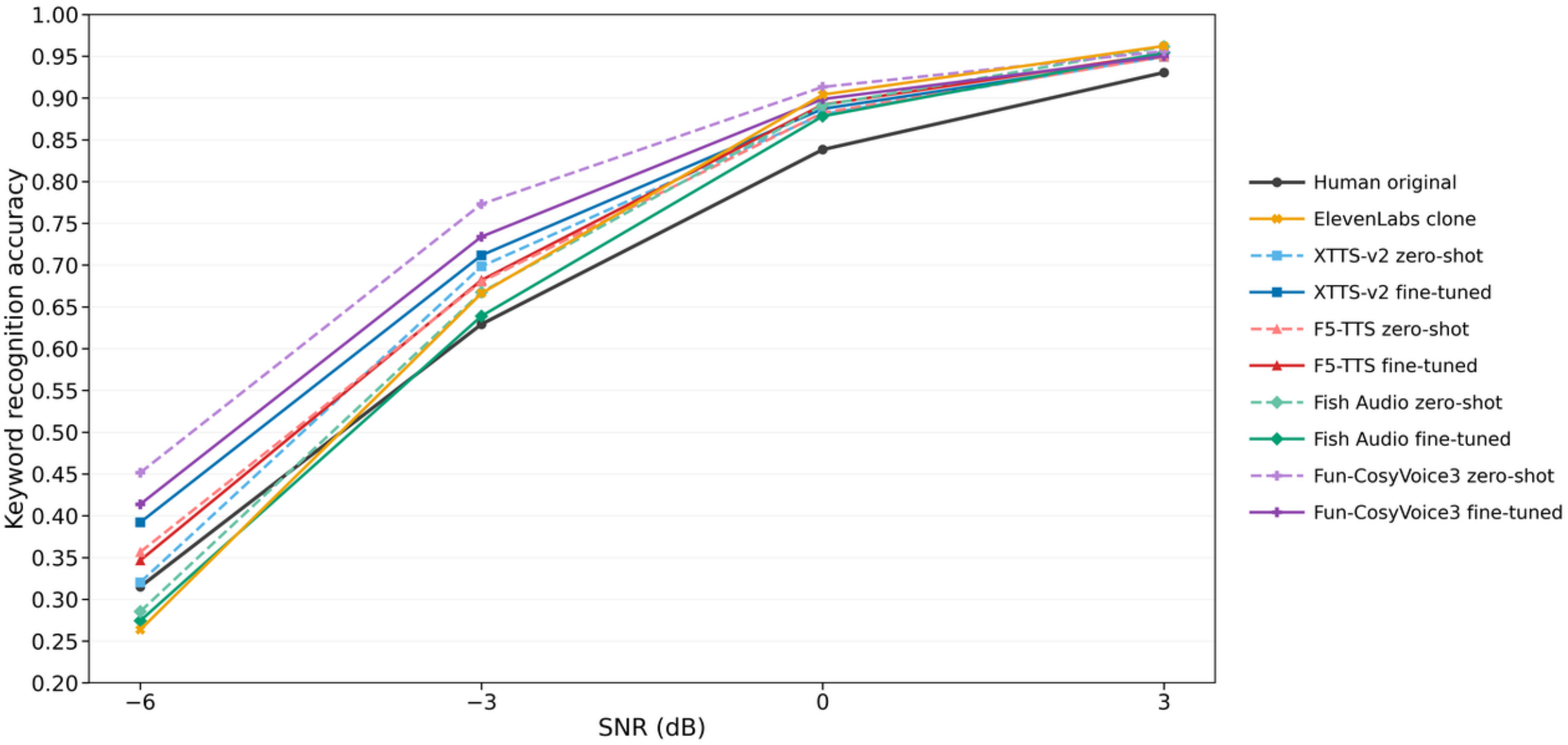

*Note.* Within the open-source systems, dashed lines indicate zero-shot conditions and solid lines indicate fine-tuned conditions.

## 3.3 Effects of Speaker-Specific Fine-Tuning

### 3.3.1 Within-System Changes in Speech-in-Noise Intelligibility

For RQ2, Figure 4 compares speech-in-noise intelligibility between zero-shot and speaker-specific fine-tuned synthesis within each open-source system across SNRs. Descriptively, differences in mean intelligibility between fine-tuned and zero-shot clones were generally small relative to the intelligibility benefits of voice cloning over human-original speech. Notable exceptions occurred at lower SNRs: fine-tuning further increased the intelligibility advantage of cloned speech for XTTS-v2 at −6 dB, whereas it reduced this advantage for Fish

Audio and Fun-CosyVoice3. For Fish Audio, intelligibility at −3 dB decreased to a level close to that of human-original speech, while for Fun-CosyVoice3, fine-tuning reduced but did not eliminate the cloning-related intelligibility advantage at −6 and −3 dB.

**Figure 4**
*Whisper Keyword Recognition Accuracy by Open-Source Voice-Cloning System, Cloning Strategy, and SNR*

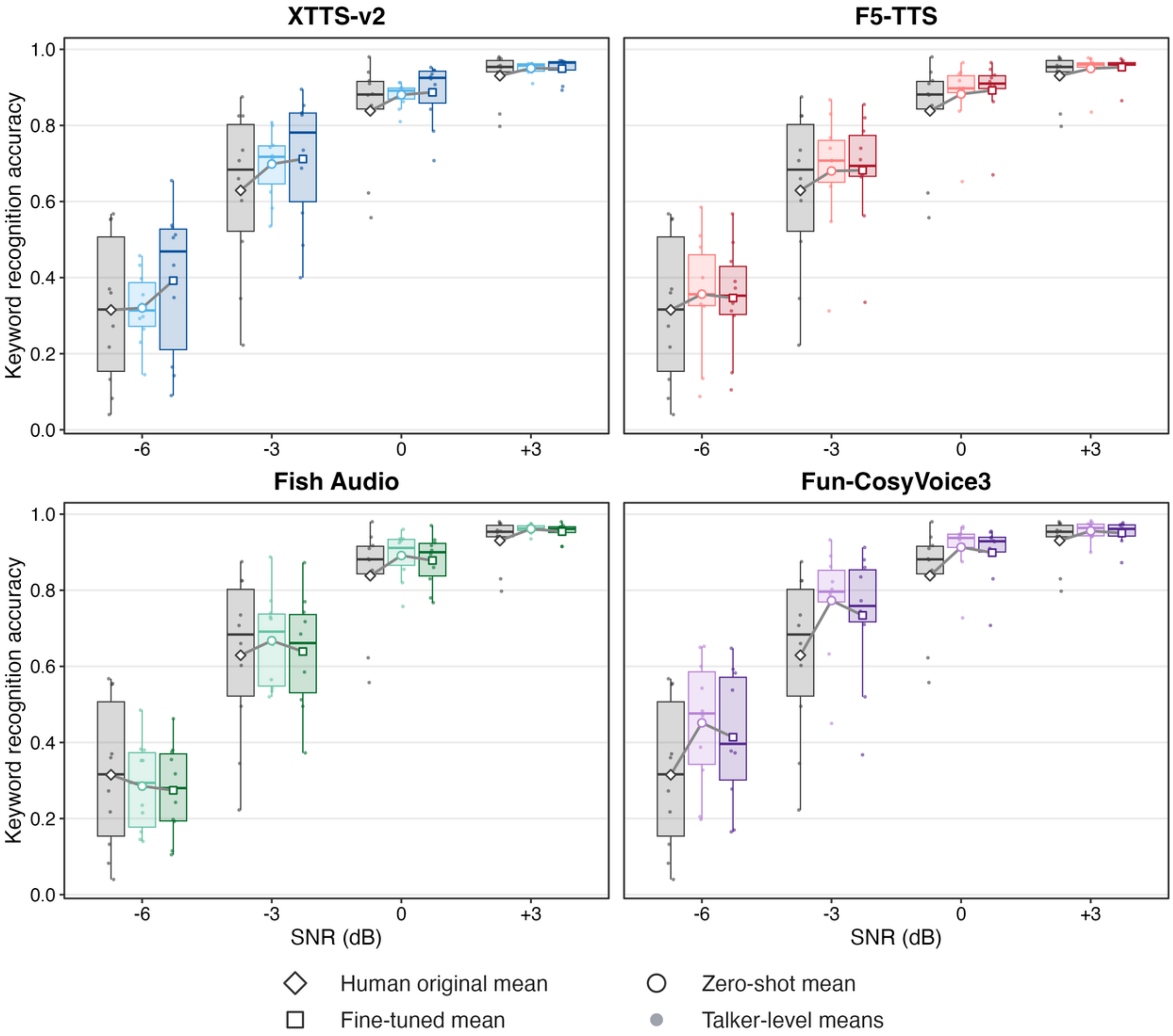

*Note.* Human-original speech is shown as a common reference in each panel. Darker shades indicate fine-tuned speech and lighter shades indicate zero-shot speech. Boxplots summarise the distribution of the ten talker-level means; each small dot represents one talker’s mean keyword recognition accuracy across 80 utterances at that SNR. Grey lines connect the human-original, zero-shot, and fine-tuned condition means within each SNR.

The second GLMM, restricted to the eight open-source cloned speech conditions, showed a significant system × cloning strategy × SNR interaction, $\chi^2(9) = 24.23$, $p = .004$ (Supplementary Table S7), indicating that fine-tuning effects varied across systems and SNRs. Follow-up contrasts therefore compared fine-tuned with zero-shot speech within each system and SNR.

Fine-tuning significantly reduced keyword recognition accuracy for Fun-CosyVoice3 at −6 dB (−4.6%, $p_Holm = .002$) and −3 dB (−4.1%, $p_Holm < .001$). Fish Audio showed a significant reduction only at −3 dB (−3.3%, $p_Holm = .040$). By contrast, XTTS-v2 showed a significant increase only at −6 dB (+8.3%, $p_Holm < .001$). F5-TTS showed no significant fine-tuning differences at any SNR. All other SNR-specific contrasts were not statistically significant. Full system-by-SNR contrasts are reported in Supplementary Table S8.

### 3.3.2 Talker-Level Human–Clone Intelligibility Correspondence

**Figure 5**
*Talker-Level Human–Clone Intelligibility Correspondence Across Voice-Cloning Conditions*

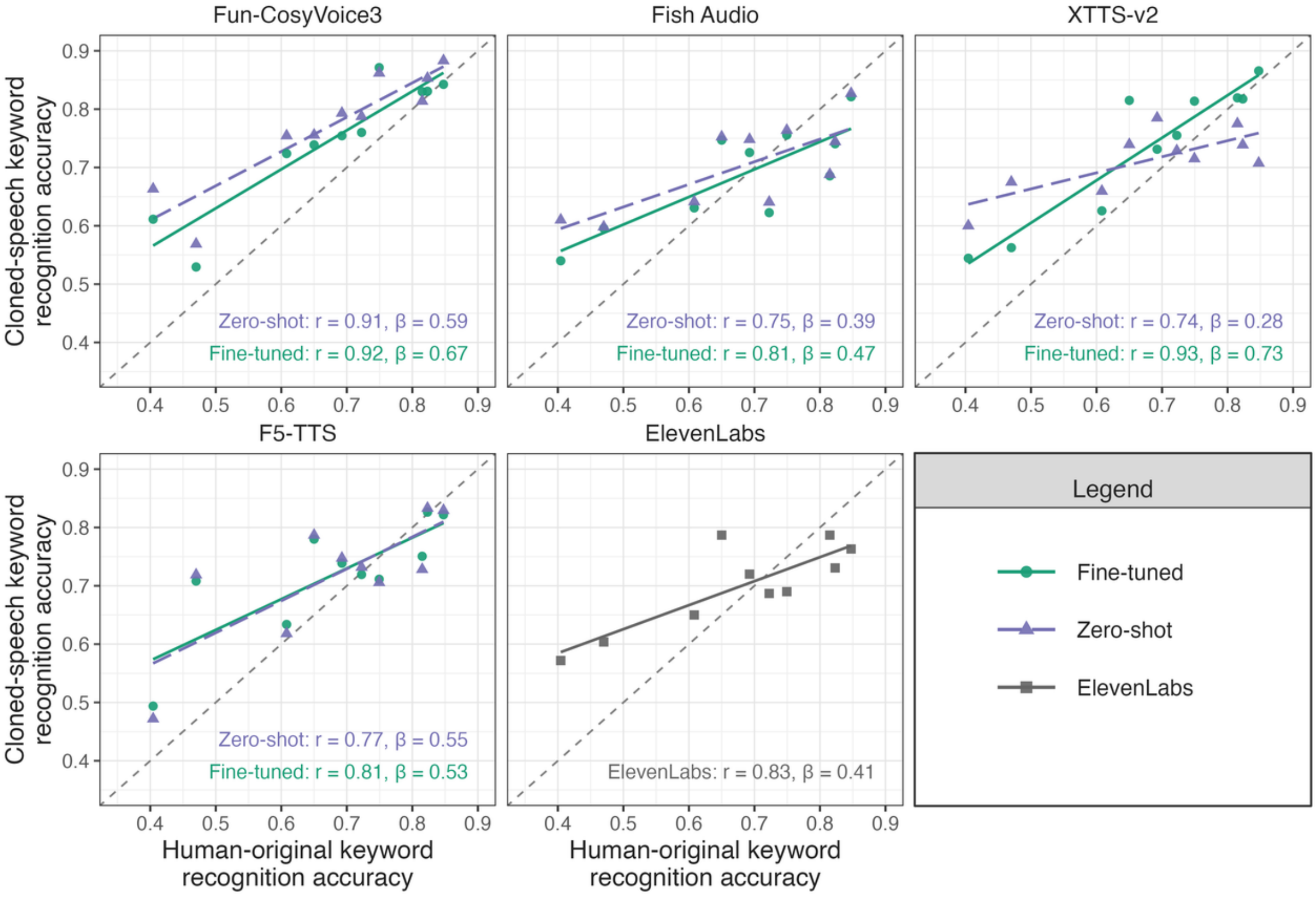

*Note.* Each point represents one talker, with cloned-speech keyword recognition accuracy plotted against the corresponding human-original accuracy averaged across SNRs. Regression lines show the fitted relationship within each cloned speech condition. The dashed diagonal indicates one-to-one correspondence with human-original intelligibility.

To further examine the effects of fine-tuning at the talker level, Figure 5 shows the correspondence between cloned-speech and human-original intelligibility, with keyword recognition accuracy averaged across the four SNRs for each talker and speech condition. For all nine cloned conditions, Pearson correlations with human-original intelligibility were positive ($rs = 0.74–0.93$), while all regression slopes were below 1 ($\beta = 0.28–0.73$), indicating substantial correspondence but reduced between-talker intelligibility differences in cloned speech. Talkers with lower human-original intelligibility tended to show larger intelligibility gains following cloning, whereas more intelligible talkers showed smaller gains or even reductions. ElevenLabs, included as a commercial reference, showed $r = 0.83$ and $\beta = 0.41$, falling within the range observed for the open-source conditions.

Descriptively, fine-tuning increased both Pearson’s r and the regression slope in three of the four open-source systems, whereas F5-TTS showed little change. These increases suggest stronger talker-level human–clone intelligibility correspondence. This pattern was most pronounced for XTTS-v2, which showed the largest increases in both Pearson’s r (0.74 to 0.93) and regression slope ($\beta$: 0.28 to 0.73), moving from the lowest to the highest values among all nine cloned conditions on both measures. Thus, fine-tuning generally improved the preservation of relative intelligibility patterns across talkers, despite its contrasting effects on absolute intelligibility at the system level.

### 3.3.3 Fine-Tuning Effects on Human–Clone Speaker Similarity

**Figure 6**
*WavLM Human–Clone Speaker Similarity Across Speech Conditions*

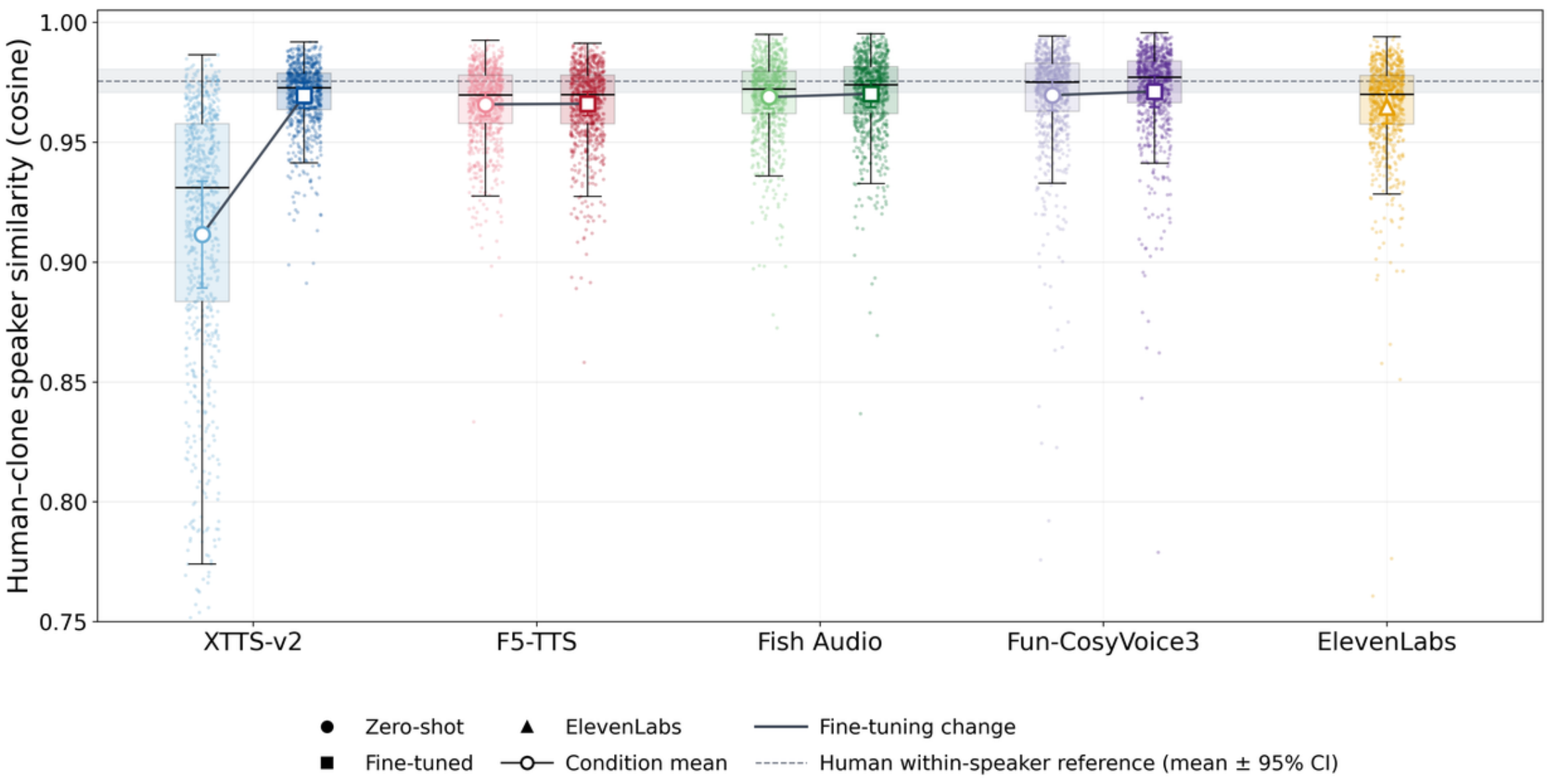

*Note.* Light points show utterance-level similarity scores, and boxplots summarise their distributions. Open markers indicate condition means with 95% confidence intervals; lines connect zero-shot and fine-tuned means within each open-source system. The horizontal reference shows the human within-speaker mean and 95% confidence interval.

In contrast to the system-dependent changes in speech-in-noise intelligibility, computationally assessed speaker similarity either remained high or increased following fine-tuning across the four open-source systems (Figure 6). Except for XTTS-v2 zero-shot (0.911), the remaining eight cloned speech conditions clustered between 0.965 and 0.971, close to the human within-speaker similarity reference (0.975). Fine-tuning significantly increased speaker similarity only for XTTS-v2 (0.911 to 0.969, $p_Holm < .001$). Full condition-level similarity scores and fine-tuning contrasts are reported in Supplementary Table S9.

### 3.3.4 Fine-Tuning Effects on Naturalness

Naturalness scores were generally high across the open-source conditions (Figure 7) and followed a broadly similar pattern to speaker similarity. Except for XTTS-v2 zero-shot (3.64), all open-source conditions scored above the ElevenLabs commercial reference (3.90). Fun-CosyVoice3 had the highest naturalness scores under both zero-shot (4.16) and fine-tuned (4.26) synthesis, numerically exceeding the human-original mean (4.08). These synthetic-over-human scores can be interpreted as high synthesis quality rather than perceptual superiority to natural speech (Z. Jia et al., 2024; Yoon et al., 2024).

Fine-tuning produced the largest increase in naturalness scores for XTTS-v2 (+0.40, $p_Holm < .001$). Fun-CosyVoice3 and Fish Audio also showed significant but smaller increases (+0.10, $p_Holm < .001$, and +0.06, $p_Holm = .004$, respectively), whereas F5-TTS showed no significant change (−0.01, $p_Holm = .199$). Notably, the significant fine-tuning-related intelligibility reductions for Fun-CosyVoice3 and Fish Audio at some SNRs occurred despite significant improvements in naturalness. Full condition-level naturalness scores and fine-tuning contrasts are reported in Supplementary Table S10.

**Figure 7**
*NISQA-TTS Naturalness Across Speech Conditions*

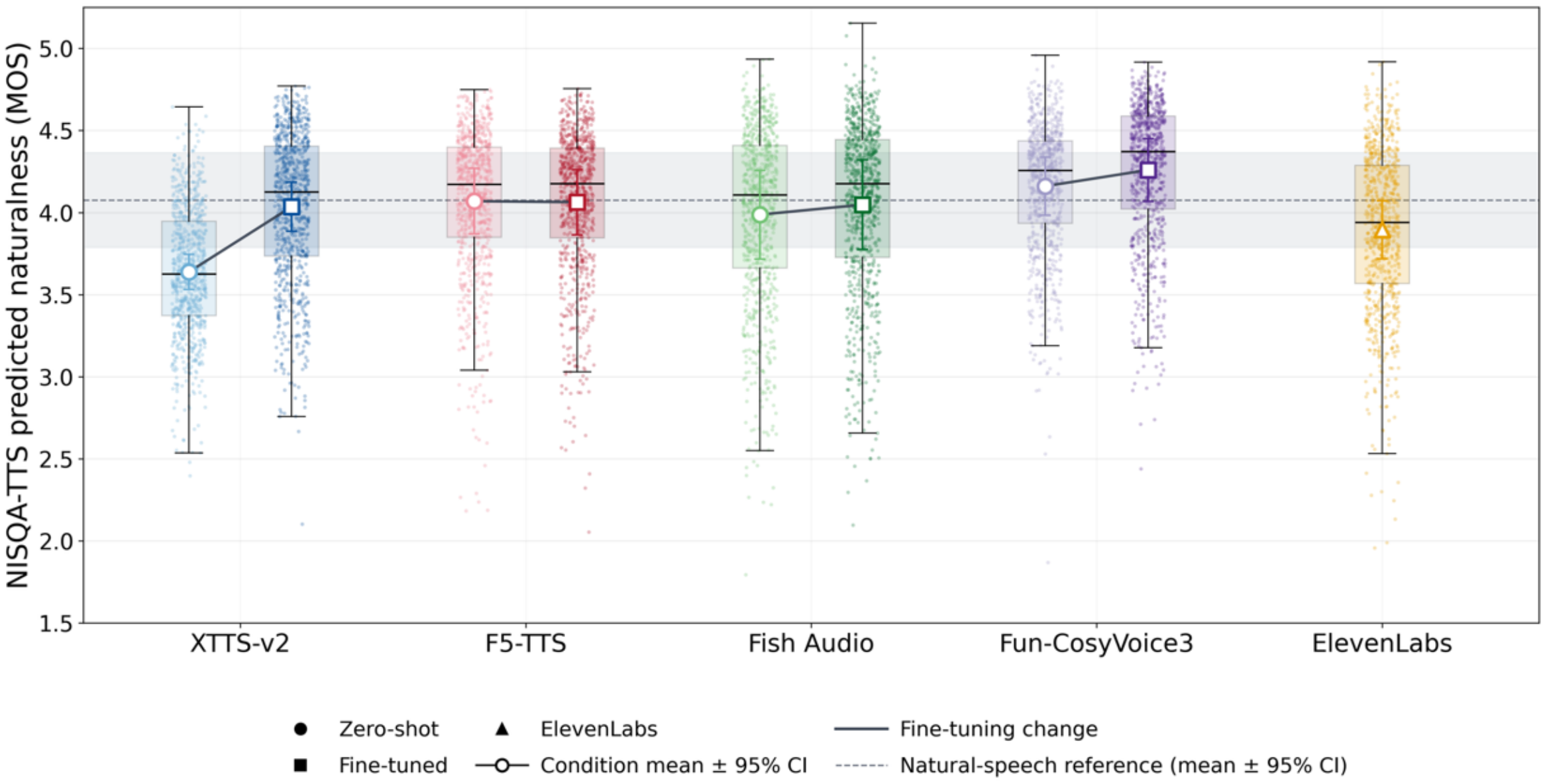

*Note.* Light points show utterance-level naturalness scores, and boxplots summarise their distributions. Open markers indicate condition means with 95% confidence intervals; lines connect zero-shot and fine-tuned means within each open-source system. The horizontal reference indicates the human-original mean and 95% confidence interval.

Taken together, speaker-specific fine-tuning produced contrasting outcomes across systems and SNRs. XTTS-v2 showed the clearest improvements across all four evaluated dimensions, whereas Fun-CosyVoice3 and Fish Audio showed significant reductions in speech-in-noise intelligibility at selected low SNRs despite significant improvements in naturalness and descriptive increases in talker-level human–clone intelligibility correspondence, with little change in their already high human–clone speaker similarity. F5-TTS showed little change across all four dimensions.

## 4. Discussion

The present study aimed to assess the generalisability of cloning-related intelligibility benefits across open-source voice-cloning systems and target talkers, and to examine the effects of speaker-specific fine-tuning on cloned speech-in-noise intelligibility relative to zero-shot synthesis. Computational evaluation enabled a large-scale comparison of ten speech conditions: four contemporary open-source voice-cloning systems under both cloning strategies, alongside matched human-original speech and an ElevenLabs commercial reference. Whisper-based intelligibility estimates accounted for 81.4% and 94.2% of the variance in human-listener keyword recognition accuracy for human-original and ElevenLabs speech, respectively, providing further support for the validity of Whisper as an objective proxy for human speech-in-noise intelligibility (Kim et al., 2024; Patman & Chodroff, 2024; Y. Yang et al., 2025).

The present computational evaluation revealed broadly consistent cloning-related intelligibility benefits across four contemporary open-source voice-cloning systems representing major generative approaches in modern voice cloning, including autoregressive, flow-matching and hybrid architectures (Tiwari et al., 2026), particularly at −3, 0 and +3 dB. These findings extend previous human-listener evidence obtained using proprietary commercial voice-cloning systems (e.g., Adank & Wang, 2026a, 2026b; Bottalico et al., 2026; Wang et al., 2026) to open-source systems offering greater technical transparency and reproducibility, while the systematic evaluation across ten target talkers broadens earlier comparisons of open-source systems limited to a single talker (Shahidi et al., 2025). Fun-CosyVoice3 stood out for its consistently high intelligibility across the tested SNRs, showing the largest cloning-related intelligibility benefits under both zero-shot and fine-tuned synthesis (up to 16.2% and 11.9%, respectively). Across all nine cloned speech conditions, talkers with lower human-original intelligibility tended to benefit more from voice cloning ($\beta = 0.28–0.73$). This pattern broadly aligns with the substantial speech-in-noise intelligibility gains previously observed for dysphonic talkers (Bottalico et al., 2026), as well as the greater increases in clean-speech intelligibility ratings for heavily accented than for standard Mandarin speech (T. Yang et al., 2026). Furthermore, extending previous investigations beyond zero-shot synthesis, the present study showed that speaker-specific fine-tuning generally maintained or improved two conventional measures of voice-cloning quality (human–clone speaker similarity and naturalness) but did not consistently improve speech-in-noise intelligibility across systems.

### 4.1 Generalisability of Cloning-Related Intelligibility Benefits

The intelligibility benefits observed across voice-cloning systems, together with the tendency for less intelligible talkers to benefit more from cloning, may reflect the interplay between target-speaker conditioning and shared acoustic-phonetic regularities learned during model pretraining. Contemporary DNN-based voice-cloning systems typically use information derived from target-speaker reference recordings to guide text-to-speech generation by a pretrained model (Casanova et al., 2022; Y. Chen et al., 2025; Y. Jia et al., 2018). Given the limited interpretability of DNN-based speaker representations, however, it is difficult to determine precisely which speaker-specific characteristics are captured from the reference recordings to guide speech synthesis (Gengembre et al., 2024). Evidence from speech perception research suggests that speaker identity and talker intelligibility depend on partially overlapping but non-equivalent acoustic-phonetic information (Baumann & Belin, 2010; Paulus et al., 2020; Remez et al., 1997). A voice-cloning model may therefore reproduce a recognisable speaker identity without faithfully reproducing all the characteristics relevant to that speaker’s intelligibility. Characteristics not fully specified through target-speaker conditioning may instead be more strongly shaped by the shared acoustic-phonetic regularities learned during pretraining, which may favour intelligibility in noise.

The tendency of these pretrained acoustic-phonetic regularities to favour intelligibility may partly reflect the composition of TTS pretraining corpora, as shaped by data collection and selection practices. Traditional TTS systems have often been trained on purpose-designed speech corpora recorded under controlled conditions, including recordings by professional voice actors, who may exhibit higher levels of speech intelligibility (e.g., Zandie et al., 2021). The development of increasingly large and capable TTS models has been accompanied by a substantial expansion in the scale and diversity of their training corpora, with growing reliance on in-the-wild speech. Nevertheless, these recordings typically undergo extensive data cleaning and quality filtering to obtain high-quality training material. For example, the Emilia corpus used to train F5-TTS employs procedures to remove background sounds and exclude low-quality speech segments (Y. Chen et al., 2025; He et al., 2024). Indeed, previous TTS research has demonstrated that training-data selection based on acoustic and articulatory characteristics can improve the intelligibility of synthesised speech (Cooper et al., 2017). Learning from such curated training data may therefore encourage TTS models to acquire acoustic-phonetic regularities that favour intelligibility under adverse listening conditions, potentially explaining both the generalisability of cloning-related intelligibility benefits across systems and the greater intelligibility gains for less intelligible talkers.

## 4.2 System-Dependent Effects of Speaker-Specific Fine-Tuning

Speaker-specific fine-tuning may alter the relative influence of target-speaker characteristics and the intelligibility-favouring acoustic-phonetic regularities learned during pretraining. The contrasting effects of fine-tuning observed across systems may partly reflect differences in their zero-shot synthesis capabilities, which have been shown to improve with increasing pretraining data volume (Du et al., 2025; Ju et al., 2024; M. Le et al., 2023). Notably, the pretrained checkpoints used for the four systems examined here were released between 2023 and 2026, with progressively larger reported pretraining data volumes in chronological order of release: approximately 27,000 h for XTTS-v2, 95,000 h for F5-TTS, one million hours for Fun-CosyVoice3, and over ten million hours of raw audio for Fish Audio S2 Pro. This pattern is consistent with the broader trend towards increasingly large-scale pretraining in contemporary speech synthesis (Do et al., 2026; Tiwari et al., 2026).

Fun-CosyVoice3 and Fish Audio, the two most recently released systems (late 2025 and early 2026, respectively) and those with the largest reported pretraining corpora, already achieved high speaker similarity and naturalness under zero-shot synthesis, leaving limited scope for fine-tuning to enhance intelligibility through further improvements in conventional voice-cloning quality. Although fine-tuning maintained high speaker similarity and modestly improved naturalness in both systems, speech-in-noise intelligibility decreased significantly for Fun-CosyVoice3 at −6 dB (4.6%) and −3 dB (4.1%) and for Fish Audio at −3 dB (3.3%). These reductions are therefore unlikely to reflect a deterioration in conventional voice-cloning quality. Rather, by adapting model parameters to individual talkers, speaker-specific fine-tuning may have increased the influence of their intelligibility-relevant characteristics on speech generation relative to that of shared acoustic-phonetic regularities learned during large-scale pretraining, thereby attenuating the cloning-related intelligibility benefit. This interpretation is consistent with the descriptive increases in talker-level human–clone correlations and regression slopes following fine-tuning, suggesting closer reproduction of individual talkers' intelligibility-relevant characteristics.

In contrast, XTTS-v2, the earliest-released system examined here (late 2023), was pretrained on by far the smallest reported corpus among the four systems and exhibited substantially weaker zero-shot speaker similarity and naturalness, leaving greater scope for improving voice-cloning quality through speaker-specific fine-tuning. This pattern is consistent with previous evaluations comparing XTTS-v2 with ElevenLabs and F5-TTS (Bakkouche et al., 2025; Hussain et al., 2025). Fine-tuning significantly improved both measures, bringing speaker similarity from a markedly lower value (0.911) into the range observed for the other cloned conditions (0.969), and increasing naturalness by approximately 0.4 points on a five-point scale (3.638 to 4.036). These improvements were accompanied by a significant intelligibility gain at −6 dB (+8.3%). The weaker zero-shot performance may reflect limitations in both capturing target-speaker characteristics and naturally integrating them into newly synthesised speech. Speaker-specific fine-tuning may have alleviated these limitations of the comparatively weaker pretrained model by enabling more effective use of target-speaker information, thereby improving voice-cloning quality (Arık et al., 2018; Casanova et al., 2024). These improvements in synthesis quality may, in turn, have contributed to the observed intelligibility gain. At the same time, XTTS-v2 exhibited the greatest descriptive increase in talker-level human–clone intelligibility correspondence following speaker-specific fine-tuning among the four systems ($r$: 0.74 to 0.93; $\beta$: 0.28 to 0.73), consistent with closer reproduction of individual talkers' intelligibility-relevant characteristics. Although such closer reproduction could have attenuated the cloning-related intelligibility benefit, this potential effect may have been outweighed by the intelligibility gains arising from improved synthesis quality.

F5-TTS, however, showed little measurable change across the evaluated dimensions following speaker-specific fine-tuning, despite declining training and validation losses, with the latter approaching an asymptote and no clear signs of overfitting. One possible explanation is that F5-TTS's training objective was not explicitly designed to optimise the perceptual and functional properties assessed here (Y. Chen et al., 2025). Previous studies have also shown that reductions in TTS optimisation loss do not necessarily translate into measurable improvements in perceptual speech quality (Choi et al., 2022; Peiró-Lilja et al., 2022). Speaker-specific fine-tuning may therefore have altered other aspects of cloned speech not captured by the computational measures employed in the present study.

Taken together, the contrasting effects of speaker-specific fine-tuning on intelligibility may reflect the interplay between two potential mechanisms, whose relative contributions may be modulated by pretraining data volume: intelligibility gains through improved conventional voice-cloning quality and intelligibility reductions through a weakened influence of intelligibility-favouring acoustic-phonetic regularities learned during pretraining as individual talker characteristics are more closely reproduced. Given the broader trend towards increasingly large-scale pretraining in contemporary speech synthesis (Do et al., 2026; Tiwari et al., 2026), improvements in zero-shot synthesis capabilities may leave progressively less scope for fine-tuning to enhance intelligibility through further quality improvements, making the intelligibility-attenuating effect of closer talker reproduction more apparent.

Our findings therefore suggest that contemporary and future large-scale pretrained systems with strong zero-shot synthesis capabilities may open up promising opportunities for communication technologies, particularly personalised and assistive applications, by enabling rapid generation of intelligibility-enhanced speech with high speaker similarity and naturalness from around 10 s of reference speech without time-consuming fine-tuning. The greater intelligibility gains observed for less intelligible talkers may be especially relevant to augmentative and alternative communication (AAC), where voice cloning could provide people with speech impairments with personalised voices that retain their speaker identity while improving intelligibility (Mills et al., 2014; Regondi et al., 2025). Related benefits may extend to personalised voice assistants and multimodal AI agents (Fang et al., 2025; Zhou et al., 2025), potentially combining familiar-voice intelligibility benefits (Domingo et al., 2020; Holmes et al., 2018) with enhanced cloned-speech intelligibility. Other potential applications include public-address and emergency-announcement systems (Adank & Wang, 2026b; Hodoshima, 2021) and real-time personalised speech resynthesis for telecommunications and assistive hearing technologies (Wairagkar et al., 2025; Zhang et al., 2026).

However, some emerging applications of voice cloning may prioritise the accurate reproduction of individual talker characteristics over intelligibility enhancement. In speech perception research and audiological assessment, voice cloning may improve the ecological validity of experimental materials by representing diverse talker characteristics, including underrepresented accents and atypical speech patterns, or facilitate controlled investigations of listeners' sensitivity to specific acoustic-phonetic characteristics (Bottalico et al., 2026; Shahidi et al., 2025; T. Yang et al., 2026). In such contexts, speaker-specific fine-tuning may be particularly valuable for more accurately reproducing individual talkers' intelligibility-relevant characteristics. The value of speaker-specific fine-tuning therefore depends on both the capabilities of the pretrained model and the intended cloning objective.

## 4.3 Limitations and Future Directions

The scale of the present comparison across voice-cloning systems, cloning strategies, talkers and SNRs made computational evaluation a practical alternative to exhaustive behavioural testing. Although Whisper keyword recognition accuracy accounted for 81.4% and 94.2% of the variance in human-listener intelligibility across talkers for human-original and ElevenLabs speech, respectively, discrepancies remained: the ElevenLabs intelligibility benefit observed by Adank and Wang (2026b) across all four SNRs was reversed at −6 dB in the present computational evaluation. This discrepancy is consistent with previously reported greater divergence between Whisper and human recognition patterns at lower SNRs (Kim et al., 2024) and may partly reflect differences in their reliance on intelligibility-relevant acoustic cues (Tuttösí et al., 2025). Nevertheless, the strong behavioural correspondence observed here and in previous studies (Kim et al., 2024; Patman & Chodroff, 2024; Y. Yang et al., 2025) supports the use of Whisper for the present large-scale comparison. The present findings can therefore inform future behavioural studies in their selection of voice-cloning systems and cloning strategies for targeted validation, with listener populations, speech materials and listening conditions tailored to specific application objectives.

The effects of pretraining data composition and volume on the observed cloning-related intelligibility benefits and the contrasting effects of speaker-specific fine-tuning could not be directly tested in the present cross-system comparison, as the systems differed substantially in model architecture, pretraining data volume and composition, including language and accent/dialect coverage, and potentially in the distribution of talker intelligibility. Future studies could systematically manipulate pretraining data composition and volume within a fixed model architecture to examine how these factors shape cloning-related intelligibility benefits and their modulation by speaker-specific fine-tuning.

# 5. Conclusion

The present computational evaluation showed that cloning-related speech-in-noise intelligibility benefits largely generalised across four contemporary open-source voice-cloning systems with diverse architectures and ten target talkers, particularly at −3, 0 and +3 dB SNR, with less intelligible talkers generally benefiting more from cloning. Fun-CosyVoice3 showed the largest benefits under both zero-shot and fine-tuned synthesis (up to 16.2% and 11.9%, respectively). These benefits may reflect intelligibility-favouring acoustic-phonetic regularities learned from curated TTS pretraining corpora. Speaker-specific fine-tuning generally maintained or improved speaker similarity and naturalness but produced system- and SNR-dependent intelligibility effects: significant gains for XTTS-v2 at −6 dB, significant reductions for Fun-CosyVoice3 and Fish Audio at selected low SNRs, and little change for F5-TTS. As increasingly large-scale pretraining strengthens zero-shot synthesis capabilities, intelligibility gains through further improvements in conventional voice-cloning quality may diminish, while closer reproduction of individual talker characteristics may weaken the influence of intelligibility-favouring pretrained regularities, potentially resulting in little or even negative net effects of fine-tuning on intelligibility.

These findings highlight the potential of large-scale pretrained systems for intelligibility-enhancing zero-shot voice cloning in assistive and personalised communication technologies, whereas speaker-specific fine-tuning of these systems may be particularly valuable for speech stimulus generation in speech perception research and audiological assessment where accurate reproduction of particular talker characteristics is required to meet specific experimental design requirements. Supported by high correspondence with available human-listener data, our large-scale computational evaluation provides an empirical basis for application-specific selection of voice-cloning systems and strategies and targeted behavioural validation.

## Acknowledgements

The authors acknowledge the use of the UCL Myriad High-Performance Computing Facility (Myriad@UCL), and associated support services, in the completion of this work.

## Data Availability

Code for voice cloning, speaker-specific fine-tuning, stimulus preparation, objective evaluation, and statistical analysis, together with model configurations and software-environment specifications, is available on GitHub (https://github.com/YangCHAO-src/tts-voice-cloning-intelligibility). The complete clean and speech-in-noise stimulus sets are available on Hugging Face (https://huggingface.co/datasets/yang-chao/voice-cloning-tts-intelligibility-stimuli). The 40 speaker-specific fine-tuned model checkpoints are available on Hugging Face (https://huggingface.co/yang-chao/voice-cloning-tts-fine-tuned-checkpoints).

## Declaration of Competing Interest

The authors declare that they have no known competing financial interests or personal relationships that could have appeared to influence the work reported in this paper.

## CRediT authorship contribution statement

**Yang Chao:** Conceptualization, Methodology, Software, Validation, Formal analysis, Investigation, Data curation, Visualization, Writing – original draft, Writing – review & editing.

**Han Wang:** Resources, Writing – review & editing.

**Patti Adank:** Resources, Writing – review & editing.

**Josef Schlittenlacher:** Conceptualization, Methodology, Supervision, Writing – review & editing.

## Declaration of generative AI and AI-assisted technologies in the manuscript preparation process

During the preparation of this work, the authors used ChatGPT (GPT-5.6, OpenAI) to refine the language of the manuscript and improve the formatting of the code. After using this tool, the authors reviewed and edited the content as needed and take full responsibility for the content of the published article.

# Supplementary Materials

## Supplementary Table S1

*System-Specific Zero-Shot Reference Configurations and Inference Settings*

| Voice-cloning system | Documented reference guidance | Selected reference configuration | Mean supplied reference duration (s) | Key zero-shot inference settings |
|---|---|---|---|---|
| **XTTS-v2** | Single or multiple reference recordings supported; voice cloning demonstrated with short reference speech (~6 s) (Casanova et al., 2024). | First 10 reference utterances[a]; supplied as 10 separate WAV files | 30.29 | gpt_cond_len = 15<br>gpt_cond_chunk_len = 5<br>max_ref_length = 5<br>temperature = 0.7<br>top_p = 0.85; top_k = 50<br>repetition_penalty = 2.0<br>length_penalty = 1.0<br>seed = 20260601 |
| **F5-TTS** | A single reference recording of <12 s is recommended; longer references are truncated (Y. Chen et al., 2025). | First 2 reference utterances[a]; concatenated into one WAV with 0.5-s intervening silence | 6.27 | nfe_step = 32<br>cfg_strength = 2.0<br>sway_sampling_coef = −1.0<br>speed = 1.0<br>seed = 666 |
| **Fun-CosyVoice3** | Zero-shot cloning uses a single prompt recording; the official demo supports prompt audio up to 30 s (Du et al., 2025). | First 7 reference utterances[a]; concatenated into one <30-s prompt WAV | 20.73 | speed = 1.0<br>seed = 42 |
| **Fish Audio S2 Pro** | Reference audio is supported for instant voice cloning; official guidance recommends clean reference speech of approximately 10–30 s (Liao et al., 2026). | First 4 reference utterances[a]; concatenated into one WAV with 0.3-s intervening silence | 12.59 | chunk_length = 300<br>max_new_tokens = 1024<br>top_p = 0.8<br>temperature = 0.8<br>repetition_penalty = 1.1<br>latency = normal<br>seed = 42 |

*Note.* Mean supplied reference durations were calculated across the ten talkers. [a] Reference utterances followed the same fixed order across systems: L50S03, L50S04, L50S07, L51S01, L52S05, L52S08, L53S01, L53S08, L54S10, and L56S06.

## Supplementary Table S2

*Selected Speaker-Specific Fine-Tuning Configurations for the Four Open-Source Voice-Cloning Systems*

| Voice-cloning system | Fine-tuned component and strategy | Training utterances per talker | Selected configuration |
| --- | --- | --- | --- |
| **XTTS-v2** | Autoregressive GPT component;<br>full-parameter fine-tuning | 570 | Batch size = 3; gradient accumulation = 38;<br>learning rate = $2 \times 10^{-6}$; maximum epochs = 80; dropout = 0;<br>seed = 20260601. |
| **F5-TTS** | Conditional flow-matching model;<br>full-parameter fine-tuning | 578 | Frame batch size/GPU = 2,600; learning rate = $1 \times 10^{-5}$;<br>maximum epochs = 80;<br>linear warm-up/decay with 50 warm-up updates;<br>dropout = 0; seed = 666. |
| **Fun-CosyVoice3** | Autoregressive component;<br>LoRA | 573 | Attention + MLP LoRA; rank = 4; $\alpha$ = 8; dropout = 0.10;<br>learning rate = $5 \times 10^{-6}$; gradient accumulation = 4;<br>maximum epochs = 80; constant learning rate; seed = 42. |
| **Fish Audio S2 Pro** | Fast-AR;<br>LoRA | 576 | Fast-AR-only LoRA; rank = 32; $\alpha$ = 16; dropout = 0.01;<br>learning rate = $1 \times 10^{-4}$; batch size = 1;<br>gradient accumulation = 9;<br>cosine schedule with 100 warm-up steps;<br>maximum steps = 1,000 (safety cap);<br>seed = 42. |

*Note.* Fast-AR = fast autoregressive; GPT = Generative Pre-trained Transformer; GPU = graphics processing unit; LoRA = low-rank adaptation; MLP = multilayer perceptron.

# Supplementary Table S3

*System-Specific Hyperparameter Search Spaces and Selected Fine-Tuning Configurations for Speaker 01*

| Voice-cloning system | Fine-tuning route | Hyperparameters explored on Speaker 01 | Final selected configuration |
| --- | --- | --- | --- |
| **XTTS-v2** | Full-parameter GPT fine-tuning | Batch size: 3, 4;<br>gradient accumulation: 21, 27, 30, 38, 42, 45, 60, 64, 84;<br>learning rate: $5 \times 10^{-6}$, $4 \times 10^{-6}$, $2.5 \times 10^{-6}$, $2 \times 10^{-6}$, $1.5 \times 10^{-6}$; maximum epochs: 40, 80;<br>LR schedule: fixed;<br>dropout: 0, 0.1. | Batch size: 3; gradient accumulation: 38;<br>learning rate: $2 \times 10^{-6}$; maximum epochs: 80;<br>dropout: 0; seed = 20260601 |
| **F5-TTS** | Full-parameter conditional flow-matching fine-tuning | Learning rate: $5 \times 10^{-6}$, $7.5 \times 10^{-6}$, $1 \times 10^{-5}$, $1.25 \times 10^{-5}$;<br>frame batch size/GPU: 1,800, 2,200, 2,600, 3,200, 4,800;<br>maximum epochs: 80, 100;<br>LR schedule: linear warm-up/decay with 50 warm-up updates;<br>dropout: 0, 0.1. | Learning rate: $1 \times 10^{-5}$;<br>frame batch size/GPU: 2,600; maximum epochs: 80;<br>LR schedule: linear warm-up/decay with 50 warm-up updates;<br>dropout: 0; seed: 666. |
| **Fun-CosyVoice3** | Official AR/LLM full-parameter fine-tuning (exploratory) | Learning rate: $5 \times 10^{-7}$, $1 \times 10^{-6}$, $2 \times 10^{-6}$;<br>maximum epochs: 40, 60, 80;<br>gradient accumulation: 4;<br>LR schedule: constant or cosine with 100 warm-up steps;<br>dropout: 0, 0.1, 0.2; | *Not retained for the final fine-tuned condition.* |
| **Fun-CosyVoice3** | AR/LLM LoRA fine-tuning | LoRA target modules: attention only, attention + MLP;<br>rank: 4, 8; $\alpha$: 8, 16; dropout: .05, .10, .20;<br>learning rate: $1 \times 10^{-5}$, $5 \times 10^{-6}$;<br>LR schedule: constant or cosine with 100 warm-up steps;<br>gradient accumulation: 4. | Attention + MLP LoRA; rank: 4; $\alpha$: 8;<br>dropout: 0.1; learning rate: $5 \times 10^{-6}$;<br>gradient accumulation: 4; maximum epochs: 80;<br>LR schedule: constant; seed = 42 |
| **Fish Audio S2 Pro** | Official Slow-AR LoRA route (exploratory) | LoRA rank: 8; $\alpha$: 16;<br>learning rate: $1 \times 10^{-4}$, $5 \times 10^{-5}$;<br>dropout: 0.01;<br>batch size / gradient accumulation: 1/9, 2/5, 3/3, 4/3;<br>maximum steps: 720, 1,080, 1,200, 3,000;<br>LR schedule: constant or cosine with 100 warm-up steps. | *Not retained for the final fine-tuned condition.* |
| **Fish Audio S2 Pro** | Fast-AR-only LoRA fine-tuning | LoRA rank: 8, 32;<br>$\alpha$: 16; dropout: 0.01, 0.10;<br>learning rate: $1 \times 10^{-4}$;<br>batch size / gradient accumulation: 1/9;<br>LR schedule: constant or cosine with 100 warm-up steps; | Fast-AR-only LoRA; rank: 32; $\alpha$: 16;<br>dropout: 0.01; learning rate: $1 \times 10^{-4}$; batch size: 1;<br>gradient accumulation: 9;<br>cosine schedule with 100 warm-up steps;<br>maximum steps: 1,000 (safety cap); seed: 42. |

*Note.* Speaker 01 was used for system-specific hyperparameter selection. For each retained configuration, the checkpoint with the lowest validation loss was used for downstream synthesis; the selected configuration was then fixed across remaining talkers. “Not retained” denotes exploratory routes evaluated during tuning but not used for the final fine-tuned condition. LR = learning rate; LoRA = low-rank adaptation; MLP = multilayer perceptron.

# Supplementary Figure S1

*XTTS-v2 Speaker-Specific Fine-Tuning Histories Across Talkers*

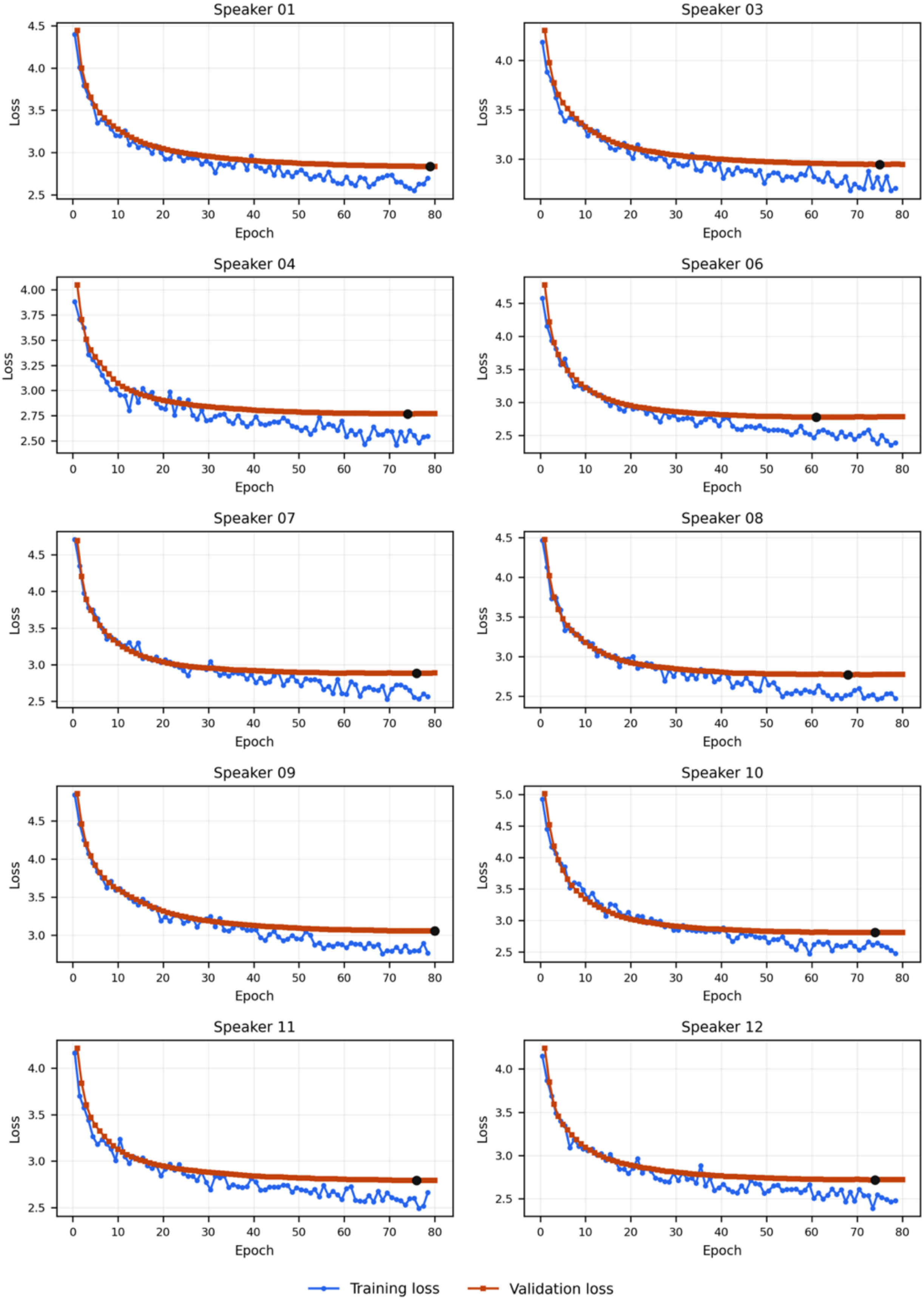

*Note.* Training and validation loss trajectories for ten talkers. Black markers indicate the retained checkpoint with the lowest validation loss. Loss values are model-specific and are not directly comparable across systems.

# Supplementary Figure S2

*F5-TTS Speaker-Specific Fine-Tuning Histories Across Talkers*

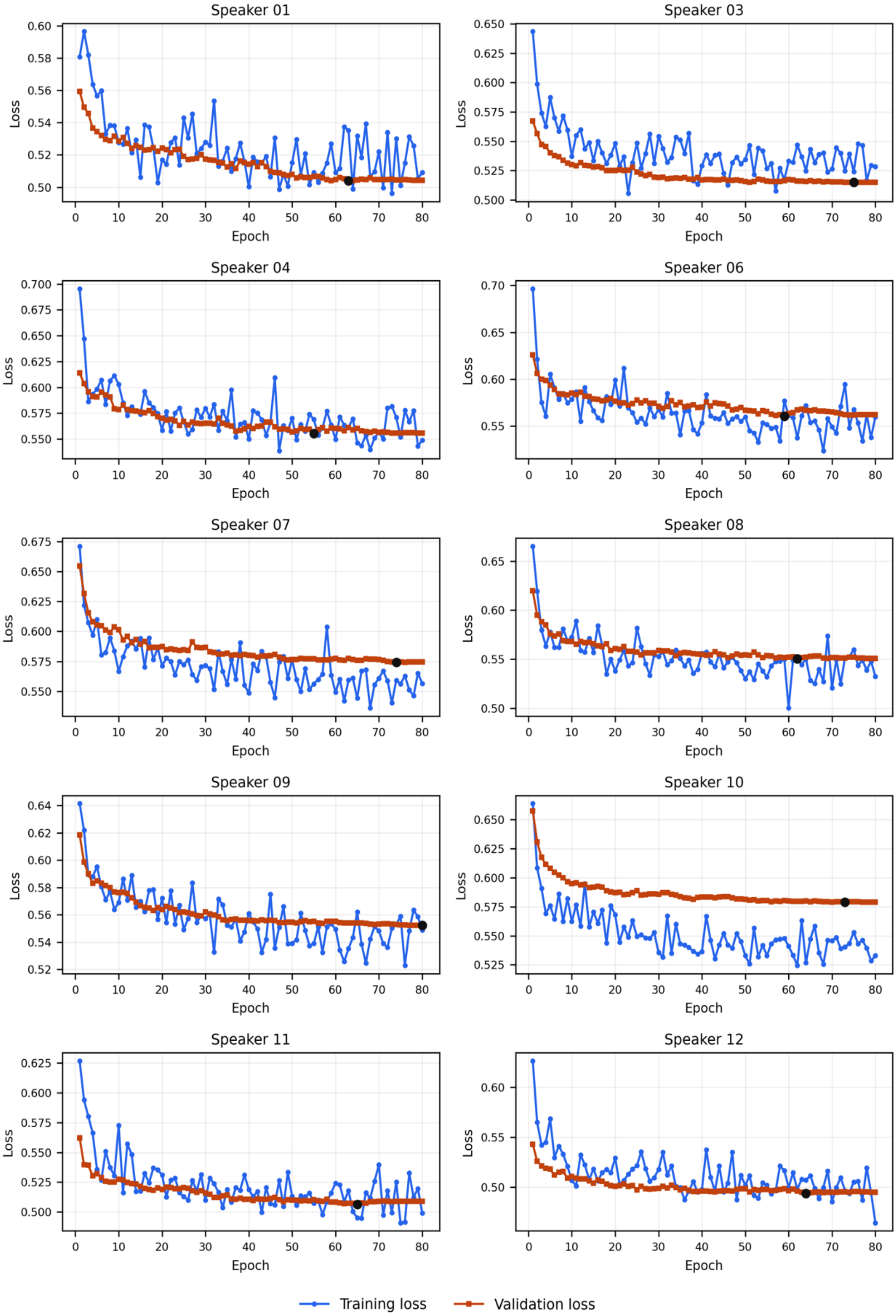

*Note.* Training and validation loss trajectories for ten talkers. Black markers indicate the retained checkpoint with the lowest validation loss. Loss values are model-specific and are not directly comparable across systems.

# Supplementary Figure S3

*Fun-CosyVoice3 Speaker-Specific Fine-Tuning Histories Across Talkers*

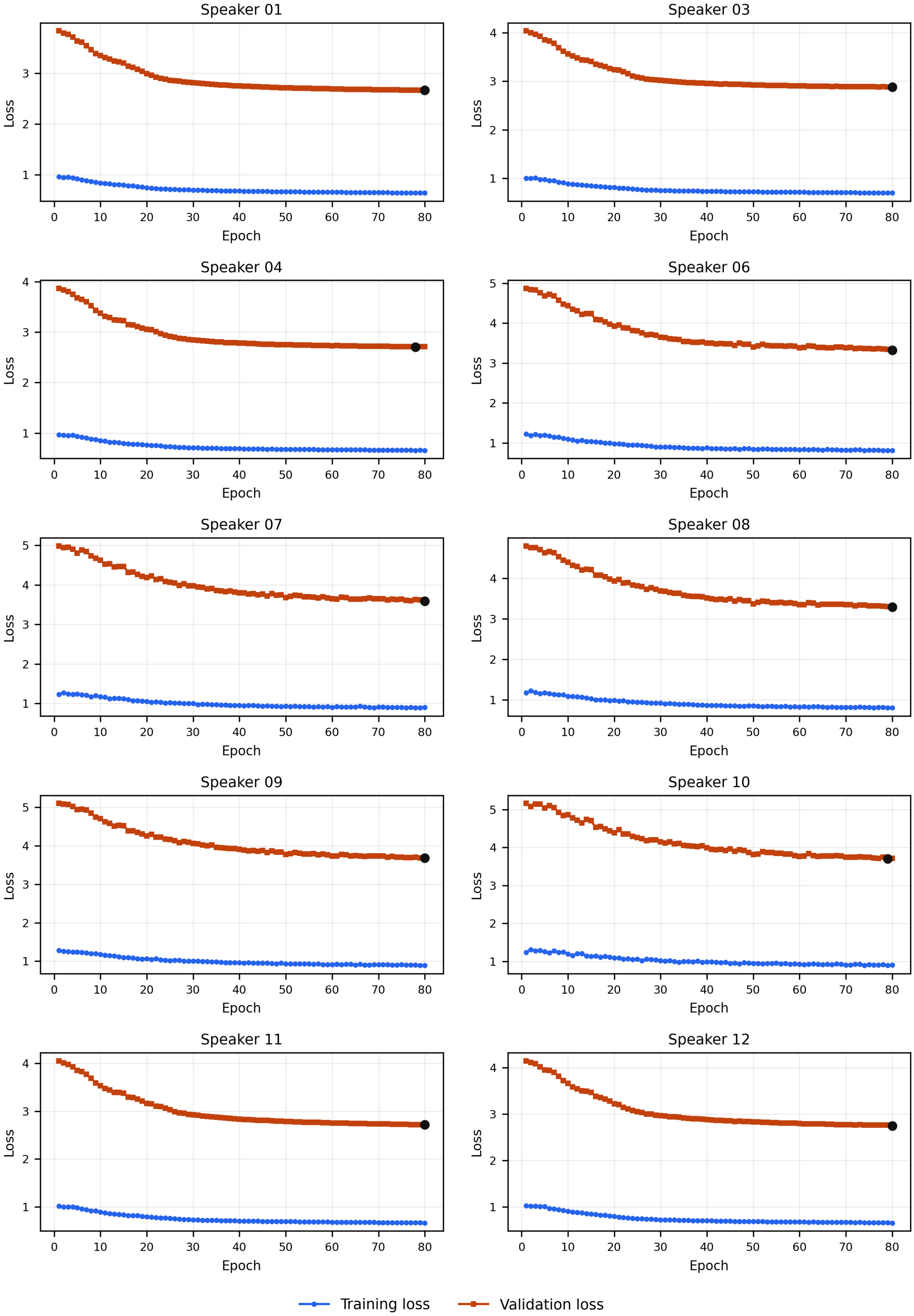

*Note.* Training and validation loss trajectories for ten talkers. Black markers indicate the retained checkpoint with the lowest validation loss. Loss values are model-specific and are not directly comparable across systems.

# Supplementary Figure S4

*Fish Audio S2 Pro Speaker-Specific Fine-Tuning Histories Across Talkers*

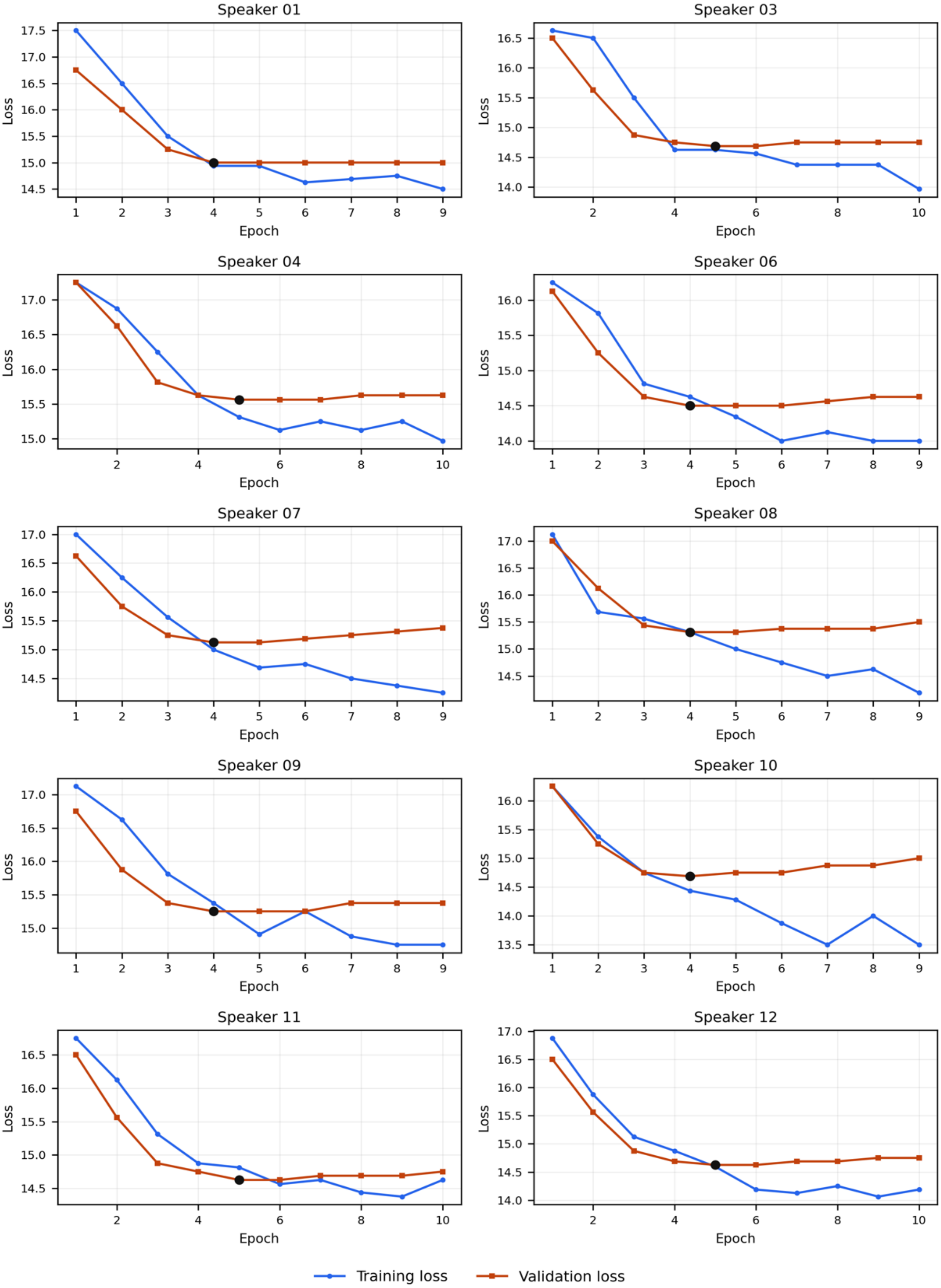

*Note.* Training and validation loss trajectories for ten talkers. Black markers indicate the retained checkpoint with the lowest validation loss. Loss values are model-specific and are not directly comparable across systems.

# Supplementary Table S4

*Talker-Level Keyword Recognition Accuracy: Behavioural and Whisper Measures*

**Panel A. Talker-level scores**

| Talker | Human-original speech | | ElevenLabs | |
|---|---|---|---|---|
| | **Behavioural accuracy** | **Whisper accuracy** | **Behavioural accuracy** | **Whisper accuracy** |
| ID01 | 0.663 | 0.851 | 0.713 | 0.766 |
| ID03 | 0.583 | 0.757 | 0.661 | 0.689 |
| ID04 | 0.659 | 0.809 | 0.761 | 0.783 |
| ID06 | 0.419 | 0.618 | 0.604 | 0.648 |
| ID07 | 0.626 | 0.647 | 0.763 | 0.784 |
| ID08 | 0.584 | 0.684 | 0.693 | 0.723 |
| ID09 | 0.309 | 0.408 | 0.531 | 0.574 |
| ID10 | 0.400 | 0.471 | 0.613 | 0.605 |
| ID11 | 0.658 | 0.828 | 0.713 | 0.736 |
| ID12 | 0.496 | 0.723 | 0.671 | 0.680 |

**Panel B. Whisper–behavioural correspondence**

| Speech condition | Objective metric | Pearson $r$ | $R^2$ (%) | $p$ |
|---|---|---|---|---|
| Human-original | Whisper keyword recognition accuracy | 0.902 | 81.4 | $< .001$ |
| ElevenLabs | Whisper keyword recognition accuracy | 0.970 | 94.2 | $< .001$ |

*Note.* Keyword recognition accuracy is shown as a proportion from 0 to 1. Scores average four equally weighted SNRs (−6, −3, 0, and +3 dB), with 80 scored behavioural trials or objective utterances per talker-condition-SNR. Blank behavioural responses were retained as zero-correct trials. Panel B uses ten complete talker pairs and unrounded scores; $p$ values are unadjusted.

## Supplementary Table S5

*Omnibus Type II Wald $\chi^2$ Tests From the 10-Condition Binomial GLMM for RQ1*

| Effect | Chi-square | df | p |
| --- | --- | --- | --- |
| Speech condition | 984.43 | 9 | **<.001** |
| SNR | 33460.97 | 3 | **<.001** |
| Speech condition x SNR | 362.56 | 27 | **<.001** |

*Note.* All-condition binomial GLMM with speech condition, SNR, and their interaction.

# Supplementary Table S6

*Cloned-Speech Versus Human-Original Contrasts Within Each SNR*

| SNR | Condition | Human EMM (prob.) | Cloned EMM (prob.) | Difference vs human (%) | Holm p | Summary |
|---|---|---|---|---|---|---|
| -6 dB | Fun-CosyVoice3 fine-tuning | 0.277 | 0.393 | +11.6% | **< .001** | higher than human |
| | Fun-CosyVoice3 zero-shot | | 0.439 | +16.2% | **< .001** | higher than human |
| | ElevenLabs clone | | 0.221 | -5.6% | **< .001** | lower than human |
| | F5-TTS fine-tuning | | 0.313 | +3.6% | **.003** | higher than human |
| | F5-TTS zero-shot | | 0.325 | +4.8% | **< .001** | higher than human |
| | Fish Audio fine-tuning | | 0.232 | -4.5% | **< .001** | lower than human |
| | Fish Audio zero-shot | | 0.244 | -3.3% | **.003** | lower than human |
| | XTTS-v2 fine-tuning | | 0.367 | +8.9% | **< .001** | higher than human |
| | XTTS-v2 zero-shot | | 0.283 | +0.6% | .579 | n.s. |
| -3 dB | Fun-CosyVoice3 fine-tuning | 0.656 | 0.776 | +11.9% | **< .001** | higher than human |
| | Fun-CosyVoice3 zero-shot | | 0.817 | +16.0% | **< .001** | higher than human |
| | ElevenLabs clone | | 0.700 | +4.3% | **< .001** | higher than human |
| | F5-TTS fine-tuning | | 0.718 | +6.1% | **< .001** | higher than human |
| | F5-TTS zero-shot | | 0.716 | +5.9% | **< .001** | higher than human |
| | Fish Audio fine-tuning | | 0.668 | +1.2% | .315 | n.s. |
| | Fish Audio zero-shot | | 0.701 | +4.5% | **< .001** | higher than human |
| | XTTS-v2 fine-tuning | | 0.751 | +9.5% | **< .001** | higher than human |
| | XTTS-v2 zero-shot | | 0.737 | +8.0% | **< .001** | higher than human |
| 0 dB | Fun-CosyVoice3 fine-tuning | 0.880 | 0.931 | +5.2% | **< .001** | higher than human |
| | Fun-CosyVoice3 zero-shot | | 0.942 | +6.3% | **< .001** | higher than human |
| | ElevenLabs clone | | 0.935 | +5.6% | **< .001** | higher than human |
| | F5-TTS fine-tuning | | 0.926 | +4.6% | **< .001** | higher than human |
| | F5-TTS zero-shot | | 0.918 | +3.8% | **< .001** | higher than human |
| | Fish Audio fine-tuning | | 0.914 | +3.5% | **< .001** | higher than human |
| | Fish Audio zero-shot | | 0.925 | +4.6% | **< .001** | higher than human |
| | XTTS-v2 fine-tuning | | 0.922 | +4.2% | **< .001** | higher than human |
| | XTTS-v2 zero-shot | | 0.916 | +3.7% | **< .001** | higher than human |
| +3 dB | Fun-CosyVoice3 fine-tuning | 0.955 | 0.969 | +1.4% | **< .001** | higher than human |
| | Fun-CosyVoice3 zero-shot | | 0.973 | +1.8% | **< .001** | higher than human |
| | ElevenLabs clone | | 0.977 | +2.2% | **< .001** | higher than human |
| | F5-TTS fine-tuning | | 0.971 | +1.6% | **< .001** | higher than human |
| | F5-TTS zero-shot | | 0.969 | +1.3% | **< .001** | higher than human |
| | Fish Audio fine-tuning | | 0.972 | +1.7% | **< .001** | higher than human |
| | Fish Audio zero-shot | | 0.977 | +2.1% | **< .001** | higher than human |
| | XTTS-v2 fine-tuning | | 0.968 | +1.3% | **< .001** | higher than human |
| | XTTS-v2 zero-shot | | 0.969 | +1.4% | **< .001** | higher than human |

*Note.* EMM = estimated marginal mean. Differences (%) are 100 × (cloned EMM − human EMM), absolute differences in keyword recognition accuracy rather than relative percentage changes. The table reports all 36 cloned-versus-human comparisons separately at −6, −3, 0, and +3 dB. P values are Holm-adjusted across nine contrasts within each SNR. Differences were calculated from unrounded EMMs; displayed EMMs are rounded to three decimal places.

## Supplementary Table S7

*Omnibus Type II Wald $\chi^2$ Tests From the Open-Source Binomial GLMM for RQ2*

| Effect | Chi-square | df | p |
| --- | --- | --- | --- |
| Voice-cloning system | 598.61 | 3 | **<.001** |
| Cloning strategy | 3.86 | 1 | **.049** |
| SNR | 26351.97 | 3 | **<.001** |
| Voice-cloning system x cloning strategy | 84.18 | 3 | **<.001** |
| Voice-cloning system x SNR | 171.2 | 9 | **<.001** |
| Cloning strategy x SNR | 7.17 | 3 | .067 |
| Voice-cloning system x cloning strategy x SNR | 24.23 | 9 | **.004** |

*Note.* Binomial GLMM restricted to the open-source voice-cloning systems, with voice-cloning system, cloning strategy, SNR, and their interactions.

## Supplementary Table S8

*Fine-Tuned Versus Zero-Shot Contrasts Within Each System and SNR*

| Voice-cloning system | SNR | Zero-shot EMM (prob.) | Fine-tuning EMM (prob.) | FT − ZS (%) | Holm p | Summary |
|---|---|---|---|---|---|---|
| Fun-CosyVoice3 | -6 dB | 0.439 | 0.394 | -4.6% | **.002** | fine-tuning lower |
| | -3 dB | 0.816 | 0.775 | -4.1% | **< .001** | fine-tuning lower |
| | 0 dB | 0.942 | 0.930 | -1.1% | .229 | no significant difference |
| | +3 dB | 0.973 | 0.969 | -0.4% | 1.000 | no significant difference |
| F5-TTS | -6 dB | 0.326 | 0.314 | -1.2% | 1.000 | no significant difference |
| | -3 dB | 0.716 | 0.718 | +0.2% | 1.000 | no significant difference |
| | 0 dB | 0.917 | 0.925 | +0.8% | 1.000 | no significant difference |
| | +3 dB | 0.968 | 0.971 | +0.2% | 1.000 | no significant difference |
| Fish Audio | -6 dB | 0.245 | 0.233 | -1.2% | 1.000 | no significant difference |
| | -3 dB | 0.701 | 0.668 | -3.3% | **.040** | fine-tuning lower |
| | 0 dB | 0.924 | 0.914 | -1.1% | .584 | no significant difference |
| | +3 dB | 0.976 | 0.971 | -0.5% | .964 | no significant difference |
| XTTS-v2 | -6 dB | 0.284 | 0.367 | +8.3% | **< .001** | fine-tuning higher |
| | -3 dB | 0.736 | 0.751 | +1.5% | 1.000 | no significant difference |
| | 0 dB | 0.916 | 0.921 | +0.5% | 1.000 | no significant difference |
| | +3 dB | 0.969 | 0.968 | -0.1% | 1.000 | no significant difference |

*Note.* EMM = estimated marginal mean; FT = fine-tuned; ZS = zero-shot. Differences (%) are 100 × (fine-tuned EMM − zero-shot EMM), absolute differences in keyword recognition accuracy rather than relative percentage changes. The table reports all 16 system-by-SNR contrasts. P values are Holm-adjusted across all 16 comparisons. Differences were calculated from unrounded EMMs; displayed EMMs are rounded to three decimal places.

## Supplementary Table S9

*WavLM Human–Clone Speaker Similarity Across Speech Conditions*

| Condition | Mean [95% CI] | FT–ZS difference [95% CI] | Holm-adjusted $p$ |
| --- | --- | --- | --- |
| Human within-speaker reference | 0.975 [0.971, 0.980] | | |
| **Fun-CosyVoice3 fine-tuned** | 0.971 [0.964, 0.978] | 0.0015 [−0.0017, 0.0047] | .616 |
| Fun-CosyVoice3 zero-shot | 0.970 [0.963, 0.976] | | |
| **Fish Audio fine-tuned** | 0.970 [0.965, 0.976] | 0.0013 [0.0003, 0.0023] | .0504 |
| Fish Audio zero-shot | 0.969 [0.964, 0.974] | | |
| **XTTS-v2 fine-tuned** | 0.969 [0.964, 0.975] | 0.0581 [0.0357, 0.0804] | **< .001** |
| XTTS-v2 zero-shot | 0.911 [0.889, 0.934] | | |
| **F5-TTS fine-tuned** | 0.966 [0.961, 0.971] | 0.0002 [−0.0003, 0.0008] | .616 |
| F5-TTS zero-shot | 0.966 [0.961, 0.971] | | |
| ElevenLabs cloned | 0.965 [0.958, 0.972] | | |

*Note. FT–ZS differences are calculated as fine-tuned minus zero-shot within each open-source system. Holm-adjusted p values correspond to the four within-system paired comparisons. The human within-speaker and ElevenLabs conditions are descriptive references. CI = confidence interval; FT = fine-tuned; ZS = zero-shot.*

## Supplementary Table S10

*NISQA-TTS Predicted Naturalness Across Speech Conditions*

| Condition | Mean [95% CI] | FT–ZS difference [95% CI] | Holm-adjusted $p$ |
|---|---|---|---|
| Natural-speech reference | 4.075 [3.787, 4.363] | | |
| **Fun-CosyVoice3 fine-tuned** | 4.259 [4.068, 4.451] | 0.099 [0.065, 0.133] | **< .001** |
| Fun-CosyVoice3 zero-shot | 4.161 [3.983, 4.338] | | |
| **F5-TTS fine-tuned** | 4.063 [3.865, 4.261] | −0.006 [−0.017, 0.004] | .199 |
| F5-TTS zero-shot | 4.070 [3.871, 4.268] | | |
| **Fish Audio fine-tuned** | 4.048 [3.775, 4.321] | 0.060 [0.029, 0.092] | **.004** |
| Fish Audio zero-shot | 3.987 [3.717, 4.258] | | |
| **XTTS-v2 fine-tuned** | 4.036 [3.886, 4.185] | 0.397 [0.310, 0.484] | **< .001** |
| XTTS-v2 zero-shot | 3.638 [3.532, 3.745] | | |
| ElevenLabs cloned | 3.896 [3.719, 4.072] | | |

*Note.* FT–ZS differences are fine-tuned minus zero-shot within each open-source system. Holm-adjusted p values correspond to the four within-system paired comparisons. Human-original and ElevenLabs conditions are descriptive references. CI = confidence interval; FT = fine-tuned; ZS = zero-shot.